\documentclass[11pt,letterpaper]{article}
\usepackage[margin=1in]{geometry}
\usepackage[T1]{fontenc}
\usepackage{lmodern}
\usepackage{amsmath,amssymb,amsthm}
\usepackage{microtype}
\usepackage{xcolor}
\usepackage{tikz}
\usepackage{booktabs}

\definecolor{inkblue}{RGB}{22,62,111}
\usepackage[colorlinks,allcolors=inkblue,bookmarksnumbered]{hyperref}
\hypersetup{
  pdftitle={The Sum-of-Squares Degree of Random k-XOR},
  pdfauthor={Zetong Zhu, Jiankang Ren, Qianli Liu},
  pdfsubject={Proof complexity of random constraint satisfaction problems},
  pdfkeywords={random k-XOR, sum of squares, strong refutation, proof complexity, Kikuchi matrices},
  pdflang={en}
}

\newtheorem{theorem}{Theorem}[section]
\newtheorem{lemma}[theorem]{Lemma}
\newtheorem{proposition}[theorem]{Proposition}
\newcommand{\E}{\mathbb E}
\newcommand{\R}{\mathbb R}
\newcommand{\eps}{\varepsilon}
\newcommand{\sd}{\mathbin{\triangle}}
\newcommand{\val}{\operatorname{val}}
\newcommand{\tr}{\operatorname{tr}}
\newcommand{\op}{\mathrm{op}}

\newcommand{\arxiv}[1]{\href{https://arxiv.org/abs/#1}{arXiv:#1}}
\newcommand{\e}{\mathrm e}
\newcommand{\pair}{\mathcal L}
\newcommand{\one}{\mathbf 1}

\newcommand{\floor}[1]{\lfloor #1\rfloor}
\newcommand{\ceil}[1]{\lceil #1\rceil}
\numberwithin{equation}{section}
\title{The Sum-of-Squares Degree of Random \(k\)-XOR}
\author{Zetong Zhu\qquad Jiankang Ren\qquad Qianli Liu}
\newcommand{\affiliation}{Dalian University of Technology}
\newcommand{\contactemail}{1781415302@mail.dlut.edu.cn}
\date{}

\begin{document}
\makeatletter
\begin{center}
  {\LARGE\bfseries \@title\par}
  \medskip
  {\large \@author\par}
  \smallskip
  \affiliation\par
  \smallskip
  {\small\textit{Contact email}\enspace
    \href{mailto:\contactemail}{\texttt{\contactemail}} (Qianli Liu)\par}
\end{center}
\makeatother

\begin{abstract}
We determine, up to constant factors, the sum-of-squares degree needed to certify that every assignment to a random $k$-XOR instance satisfies at most a $1/2+\varepsilon$ fraction of its equations. For $m$ equations on $n$ variables, write $\Delta=m/n$ for the density and $R=n/\Delta^{2/(k-2)}$. For fixed $k\ge 3$ and $0<\varepsilon<1/2$, the degree is $\Theta_{k,\varepsilon}(\max\{1,R\})$ with probability $1-\exp(-\Omega_{k,\varepsilon}(m))$ whenever $\Delta\ge C_{k,\varepsilon}$. If $\Delta\ge 1$ and $R\to\infty$, then with high probability over the supports, every choice of right-hand sides admits a degree-$\Omega_k(R)$ pseudoexpectation satisfying all equations exactly. To remove the logarithmic loss in the lower bound, we count pairings of variable occurrences that admit recursive balanced cuts. When the cut condition first fails in a narrow derivation, we find at most three earlier lines such that many variables occur at least three times in the union of their equation sets. For the upper bound, we analyze the normalized Kikuchi matrices of Schmidhuber and Hastings using a trace of length proportional to the logarithm of the number of rows. This covers densities that grow arbitrarily slowly.
\end{abstract}

\section{Introduction}

Gaussian elimination decides whether a system of parity equations has a solution.
Strong refutation asks for more. Can we certify that \emph{every} assignment
violates nearly half the equations? If the system is random, a union bound
shows that this holds with high probability as soon as the number of
equations is a sufficiently large multiple of the number of variables.
To certify it for a given system, we need a proof that can be checked from
the equations themselves. We determine the degree required by the
sum-of-squares (SoS) proof system.

A random \(k\)-XOR instance \(I\) has \(n\) variables \(x_i\in\{-1,1\}\)
and \(m\) equations
\[
              \prod_{i\in F_a} x_i=b_a,\qquad a=1,\ldots,m.
\]
The supports \(F_a\) are independent uniform \(k\)-subsets of
\([n]=\{1,\ldots,n\}\). The \(b_a\)'s are independent uniform signs,
independent of the supports. We distinguish occurrences of the same
support. Let \(\val_I(x)\) be the fraction of equations satisfied by \(x\).
We ask for the least SoS degree \(D_\eps(I)\) certifying
\(\val_I(x)\le 1/2+\eps\). We count even degrees starting at the first
one at least \(k\), as specified in Section~\ref{sec:prelim}.

For density \(\Delta=m/n\), a factor of \(\log\Delta\) has separated the
general SoS lower bound of Kothari, Mori, O'Donnell and Witmer~\cite{KMOW}
from the degree suggested by the recent upper bound of Schmidhuber and
Hastings~\cite{SH}. We close this gap. Write
\[
     \alpha=\frac{k-2}{2},\qquad R=\frac{n}{\Delta^{1/\alpha}},
     \qquad R_+=\max\{1,R\}.
\]
\begin{theorem}[Fixed accuracy]\label{thm:main}
Fix \(k\ge3\) and \(0<\eps<1/2\). There are constants \(C\ge1\)
and \(c>0\), depending only on \(k,\eps\), such that for every \(n\ge k\)
and \(m\ge Cn\),
\[
    \Pr\!\left[cR_+\le D_\eps(I)\le C R_+\right]\ge 1-\e^{-cm}.
\]
\end{theorem}

For example, at \(k=3\) the degree scales as \(n/\Delta^2\)
until it reaches constant order at \(m\asymp n^{3/2}\). At
\(\Delta=\log n\) it is of order \(n/(\log n)^2\). The constants in
Theorem~\ref{thm:main} are uniform in the density.

The lower bound comes from a stronger statement about the entire system
of equations. A pseudoexpectation is a consistent choice of low-degree
moments that assigns a nonnegative value to each square in the degree
range. It satisfies an equation exactly if the equation holds in these
moments even after multiplication by any polynomial of admissible degree.

\begin{theorem}[Exact satisfaction]\label{thm:exact}
For every fixed \(k\ge3\) there is a constant \(c_k>0\) with the following
property. Suppose \(\Delta\ge1\) and \(R\to\infty\). With probability
\(1-o(1)\) over \(F_1,\ldots,F_m\), for every \(b\in\{-1,1\}^m\)
there exists a pseudoexpectation of degree at least \(c_kR\) satisfying
all \(m\) equations exactly.
\end{theorem}

One can choose the signs after inspecting the supports. The pseudoexpectation
may depend on those signs. In particular, even ruling out perfect
satisfiability requires degree \(\Omega_k(R)\) in this regime.
The two theorems have different failure probabilities for a concrete reason.
With probability \(1/\binom nk\) the first two supports coincide, in which
case opposite signs prevent exact satisfaction. A single such conflict
changes the optimum fraction by very little. We use this stability to
obtain the exponential probability bound at fixed accuracy.

\subsection{Prior bounds}

Grigoriev~\cite{Gri} proved a linear degree lower bound for Tseitin
contradictions in the Positivstellensatz calculus. Schoenebeck~\cite{Sch}
proved a linear lower bound for random \(k\)-XOR at constant density.
His width argument already allows adversarial signs. For growing density,
the general lower bound of~\cite[Theorem~7.1]{KMOW} gives degree
\(\Omega_k(R/\log\Delta)\) at fixed failure probability. To specialize
their result, observe that fixing any \(k-1\) variables in a parity equation
leaves exactly one satisfying extension. Thus the uniform distribution on
its solutions is \((k-1)\)-wise uniform, whereas no distribution on these
solutions can be \(k\)-wise uniform. Their parameter \(C(P)\) is therefore
\(k\). Negating literals gives a uniform right-hand side, and forgetting
the order of a uniform tuple of distinct variables gives our support law.

At \(\widetilde O(n^{k/2})\) equations, Allen, O'Donnell and
Witmer~\cite[Corollary~4.2]{AOW}, building on Barak and Moitra~\cite[Section~3.2]{BM},
gave constant-degree strong refutations. Raghavendra, Rao and
Schramm~\cite[Theorem~1.3]{RRS} obtained the tradeoff between degree and density up to
polylogarithmic factors. Wein, El Alaoui and Moore~\cite[Section~6.1]{WAM} introduced
the Kikuchi hierarchy and applied it to even arities. Guruswami, Kothari
and Manohar~\cite[Definition~6.2]{GKM} developed a variant for odd arities.

At fixed accuracy, the normalized Kikuchi matrices of Schmidhuber and
Hastings~\cite[Theorem~2.5 and Corollary~10.4]{SH} give degree
\(O_k(\ell)\) proofs at the sample scale
\begin{equation}\label{eq:scale}
           m\ \ge\ C_{k,\eps,\delta}\,\frac{n^{k/2}}{\ell^\alpha}.
\end{equation}
Their condition~(2.3) requires \(\ell\log n\le n^{1-\delta}\) for
fixed \(\delta>0\), with a constant lower cutoff depending on the parity.
They certify both signs of \(2\val_I-1\) and bound the bit complexity
of explicit evaluation for \(m=n^{O_k(1)}\). Their matching inference
lower bounds concern polynomial degree in the input signs. SoS degree
measures degree in the assignment variables~\cite[Remarks~2.9 and~11.13]{SH}.

Since \(m=n^{k/2}/R^\alpha\), the level suggested by~\eqref{eq:scale}
is a constant multiple of \(R_+\). It meets their level condition at
polynomially growing densities. If \(\Delta\to\infty\) but
\(\Delta=n^{o(1)}\), then \(R=n^{1-o(1)}\) and no fixed \(\delta>0\)
works. We prove the degree bound throughout this range as well.
Our upper bound concerns certificate degree. At odd arity we sample
a root in each equation to bound the probability that an instance admits
a certificate. We give no deterministic algorithm for choosing the roots.

\subsection{Proof ideas}

\paragraph{Which sets of equations can occur in a derivation?}
Multiplying two parity equations cancels variables common to both.
A width-\(w\) derivation keeps at most \(w\) variables on every line.
Schoenebeck's construction turns the absence of a narrow contradiction
into a pseudoexpectation. The problem is therefore to rule out \emph{every}
narrow contradiction, allowing arbitrary reuse of lines.

Each line is a product of some set of input equations, after cancelling
repeated uses in pairs. For a set of \(t\) equations giving such a line,
at most \(w\) variables can occur just once. For \(w\le t\le n\), the expected number of sets
with this property is at most
\[
          [C_k\Delta(t/n)^\alpha]^t(n/t)^{w/2}.
\]
For the bracket to be small we want \(t\) at most a small constant
times \(R\). At \(t\) of order \(R\) and \(\Delta\) growing, absorbing
the last factor into a constant to the power \(t\) requires
\(w=O(t/\log\Delta)\).

Our lower bound uses the variables occurring exactly twice. Each joins
its two equations by an edge in a multigraph. For a prescribed
width bound \(w\), we require every induced subgraph on more than
\(w\) vertices to admit a balanced cut of size \(O(w)\). The proof has
to account for equations that disappear during the derivation. Following
earlier lines backwards gives a balanced partition. A crossing variable
that cancels on the earlier line must occur again outside the current set.
If the cut is too large, the two premises and this earlier line together
contain many such third occurrences. Their union is amenable to counting
because each of the three lines precedes the first failure.

Recursive cuts reduce the effective number of choices for the partner
of each occurrence from order \(t\) to order \(w\). Assigning vertices to the final blocks costs a factor
of order \((t/w)^t\) up to constants to the power \(t\). Combined with
the bound \((\e m/t)^t\) for choosing the equations this gives
\((C_km/w)^t\). The bracket above becomes \(C_k\Delta(w/n)^\alpha\).
We can now examine lines on the larger scale \(t\asymp w\log(n/w)\)
while keeping \(w\) proportional to \(R\).

\paragraph{How long should a trace be?}
The upper bound uses a matrix with \(N=\binom n\ell\) rows. Its quadratic
form on the degree-\(\ell\) monomials encodes the objective at even arity
and a selected part of a sum of squares at odd arity.
We use the matrices, normalization and walk analysis of
Schmidhuber and Hastings~\cite[Sections~5, 6 and~9]{SH}. The key choice
in our analysis is the order of the trace moment.

A trace of order \(2t\) has to overcome a factor \(N\) for the starting
row. Increasing \(t\) also increases the chance that a step revisits
variables used earlier. In the walk count the relevant ratio is bounded by
\[
                    C_k(t/n)\exp(2t/\ell).
\]
At \(t\) proportional to \(\ell\log n\) this estimate becomes ineffective
near linear levels. Yet it suffices that \(N^{1/(2t)}\) be bounded.
Taking \(t\) a small constant times \(\ell\log(\e n/\ell)\) does this
and makes the ratio small as soon as \(n/\ell\) exceeds a constant.
A related choice of trace length appears in the hypergraph
Moore bound argument of~\cite[pp.~2--3]{SHM}. For our random matrices we also
have to control steps involving two dependent moves at odd arity,
particularly when only one equation has been seen before.

Sections~\ref{sec:width} and~\ref{sec:count} prove the exact lower
bound. Sections~\ref{sec:matrices}--\ref{sec:certificates} construct and
analyze the spectral certificates. Section~\ref{sec:degree} proves the
fixed-accuracy theorem by concentration of the SoS optimum on both
sides of the degree threshold.

\clearpage
\section{The Boolean SoS relaxation}\label{sec:prelim}

Fix \(k\ge3\) and \(n\ge k\). All polynomials are real.
We reduce modulo \(x_i^2=1\) and always
measure degree after multilinear reduction unless specifying the degree
budget for a product or a square. Write \(x^S=\prod_{i\in S}x_i\),
including \(x^\varnothing=1\). Then
\(x^S x^T=x^{S\sd T}\), where \(\sd\) denotes symmetric difference.
The characters \(x^S\) form an orthonormal basis of functions on the
uniform Boolean cube. Indeed, every nonconstant character has mean zero
by flipping one of its variables, and there are \(2^n\) characters.
Thus equality on the cube is equivalent to equality after reduction.
Let \(\mathcal P_j\) be the span of the characters with \(|S|\le j\).

It is convenient to center the fraction of satisfied equations. Since
the indicator of equation \(a\) is \((1+b_ax^{F_a})/2\), we have
\begin{equation}\label{eq:V}
    V_I(x)=\frac1m\sum_{a=1}^m b_a x^{F_a}
          = 2\val_I(x)-1 .
\end{equation}
We often omit \(I\). Table~\ref{tab:notation} collects the main parameters.
All logarithms are natural.
Symbols such as \(C_k\) denote positive constants depending only on \(k\)
and may change between estimates. We write \(f\lesssim_k g\) for
\(f\le C_k g\) and \(f\asymp_k g\) if both comparisons hold.

\paragraph{Certificates and moments.}

For \(D=2d\), a degree-\(D\) SoS certificate for \(f\ge0\) is an
identity \(f=\sum_j p_j^2\) on the cube with \(p_j\in\mathcal P_d\).
Thus \(D_\eps(I)\) is the least even \(D\ge k\) giving such a certificate
for \(2\eps-V\), with value \(\infty\) if none exists.
A degree-\(D\) pseudoexpectation is a linear functional
\(L:\mathcal P_D\to\R\) with \(L(1)=1\) and \(L(p^2)\ge0\) for all
\(p\in\mathcal P_d\). Its moment matrix
\[
               M_L(A,B)=L(x^{A\sd B}),\qquad |A|,|B|\le d,
\]
is positive semidefinite, as its quadratic form at the coefficient
vector of \(p\) is \(L(p^2)\). The converse follows from the same identity.
The diagonal entries equal one. The \(2\)-by-\(2\) principal minors
give \(|M_L(A,B)|\le1\). Any \(S\) of size at most \(2d\) splits into
two disjoint sets of size at most \(d\), so
\begin{equation}\label{eq:momentbound}
                 |L(x^S)|\le 1 \quad (|S|\le D).
\end{equation}

We say \(L\) \emph{satisfies} equation \(a\) \emph{exactly} when
\[
      L\big((x^{F_a}-b_a)p\big)=0\quad(p\in\mathcal P_{D-k}).
\]
Taking \(p=1\) for all equations gives \(L(V)=1\).
Applying \(L\) also precludes a refutation
\(-1=\sum_j p_j^2+\sum_a q_a(x^{F_a}-b_a)\) with
\(\deg p_j\le d\) and \(\deg q_a\le D-k\).

\paragraph{The relaxation value.}
We impose only the Boolean relations when defining
\begin{equation}\label{eq:Z}
                  Z_D(I)=\max_L L(V_I).
\end{equation}
The feasible set is independent of \(I\). It is nonempty (use uniform expectation),
closed by the matrix criterion and bounded by~\eqref{eq:momentbound}.
The maximum exists and \(Z_D(I)\le1\).

\begin{lemma}[Duality on the cube]\label{lem:dual}
Let \(D=2d\). For \(f\in\mathcal P_D\), a degree-\(D\) certificate for \(f\ge0\)
exists if and only if \(L(f)\ge0\) for every degree-\(D\)
pseudoexpectation. Consequently
\begin{equation}\label{eq:dual}
                D_\eps(I)\le D\quad\Longleftrightarrow\quad Z_D(I)\le2\eps
                \qquad (D\ge k,\ D\text{ even}).
\end{equation}
\end{lemma}
\begin{proof}
Positivity on squares gives one direction. For the other, let
\(v=(x^A)_{|A|\le d}\). A polynomial is a degree-\(D\) sum of squares
exactly when it equals \(v^\top P v\) for some \(P\succeq0\).
Indeed, \((a^\top v)^2=v^\top aa^\top v\), and a positive semidefinite
matrix is a sum of such rank-one matrices. The set \(\mathcal K\) of
these polynomials is a convex cone by linearity in \(P\).

For uniform \(x\), orthonormality gives \(\E_x[vv^\top]=I\).
Hence the constant coefficient of the reduced polynomial is
\[
    \E_x[v^\top P v]=\tr(P\,\E_x[vv^\top])=\tr P .
\]
If \(v^\top P_jv\) converges in coefficients with \(P_j\succeq0\),
the traces stay bounded. The nonnegative eigenvalues of \(P_j\) have
bounded sum and hence bounded sum of squares. The matrices therefore
have a convergent subsequence whose positive semidefinite limit
represents the limiting polynomial. Thus \(\mathcal K\) is closed.

Use the Euclidean inner product on character coefficients. For
\(f\notin\mathcal K\), choose a nearest \(g\in\mathcal K\).
It suffices to minimize over the intersection of \(\mathcal K\) with
the closed ball of radius \(\|f\|\) about \(f\), a compact set containing
zero. For \(h\in\mathcal K\) and \(0\le s\le1\), convexity gives
\(g+s(h-g)\in\mathcal K\). The squared distance
\(\|g+s(h-g)-f\|^2\) is minimized at \(s=0\) on this segment.
Its right derivative there is nonnegative, so
\(\langle g-f,h-g\rangle\ge0\).
Taking \(h=0,2g\) gives \(\langle g-f,g\rangle=0\). Thus
\(\lambda(h)=\langle g-f,h\rangle\) is nonnegative on \(\mathcal K\)
and \(\lambda(f)=-\|g-f\|^2<0\).
If \(\lambda(1)=0\), its positive semidefinite moment matrix has zero
diagonal and hence vanishes. Since every character in \(\mathcal P_D\)
occurs as an entry, this contradicts \(\lambda(f)<0\). Dividing by
\(\lambda(1)>0\) gives a pseudoexpectation with negative value on \(f\).
Apply this equivalence to \(2\eps-V\) to get~\eqref{eq:dual}, since a
certificate at a smaller degree is also valid at degree \(D\).
\end{proof}

\begin{table}[!ht]
\setlength{\belowcaptionskip}{5pt}
\centering
\caption{Main parameters in the lower and upper bounds.}
\label{tab:notation}
\small
\renewcommand{\arraystretch}{1.13}
\begin{tabular}{@{}p{.36\linewidth}@{\hspace{.03\linewidth}}p{.61\linewidth}@{}}
\toprule
\multicolumn{2}{@{}l}{\textbf{Global parameters}}\\
\(\Delta=m/n,\ \alpha=(k-2)/2\) & Density and the exponent in \(m=n^{k/2}/R^\alpha\).\\
\(R=n/\Delta^{1/\alpha},\ R_+=\max\{1,R\}\) & Degree scale and its constant-order cutoff.\\
\(D_\eps(I),\ Z_D(I)\) & Certifying degree and degree-\(D\) SoS optimum.\\
\midrule
\multicolumn{2}{@{}l}{\textbf{Lower bound}\quad Sections~\ref{sec:width}--\ref{sec:count}}\\
\(U\subseteq[m],\ \partial U\) & Label of a line and the variables of odd multiplicity.\\
\(s(U),\ G(U),\ q(U)\) & Singleton count, pairing graph and excess multiplicity.\\
\(w=\floor{\eta_k R},\ \rho=n/w\) & Width cutoff, with \(\eta_k\) a small constant.\\
\(T=\ceil{w\log\rho}\) & Threshold for the number of indices in a label.\\
\midrule
\multicolumn{2}{@{}l}{\textbf{Upper bound}\quad Sections~\ref{sec:matrices}--\ref{sec:degree}}\\
\(r=\floor{k/2},\ \ell,\ N=\binom n\ell\) & Residual size \(2r\), row size \(\ell\) and number of rows.\\
\(P_1,\ P_2\) & Legal starting rows per index or disjoint pair.\\
\(G_{SS},\ d_0\) & Degree bound at \(S\) and mean full degree.\\
\(\mu=(m/n)(\ell/n)^r\) & Scale of the legal count per root and row.\\
\(X=n/\ell,\ t=\floor{\ell\log(\e X)/16}\) & Ratio of ground set size to row size and half the walk length.\\
\(X_0(k),\ X_1(k,\eps)\) & Lower cutoffs on \(X\) for the trace bound and target accuracy.\\
\(P,\ O,\ W\) & Used indices, active indices and points seen so far.\\
\(\chi,\ \chi_*,\ K=(\ell+2\chi_*)/r\) & Current excess, total excess and bound on active legal choices.\\
\(z=C_0t/n\) & Factor per old exterior point at first use.\\
\(m_0=\ceil{A_0n X^\alpha}\) & Initial sample size at level \(\ell\) for \(X\ge X_1\).\\
\(\ell=\ceil{BR_+}\) & Level for the full sample, with \(B^\alpha\ge 2A_0\).\\
\bottomrule
\end{tabular}
\end{table}

\clearpage
\section{Narrow derivations and balanced cuts}\label{sec:width}

\subsection{Which parity equations can a pseudoexpectation enforce?}

An XOR derivation starts with input equations and the identity \(1=1\).
A new line follows by the rule
\[
             \frac{x^A=a\qquad x^B=b}{x^{A\sd B}=ab}.
\]
Any line may be used any number of times. The width is the largest
number of variables on a line, including the inputs used. A refutation
ends in \(1=-1\). This is the XOR proof system of
Schoenebeck~\cite[Definition~10]{Sch}.

The rule suggests assigning to each character its derived value, leaving
other moments zero. The point requiring proof is positivity. Equivalence
classes of terms already appear in Grigoriev's argument for parity
\cite{Gri}. We give the character construction of
Schoenebeck~\cite[Lemma~13]{Sch}.

\begin{lemma}\label{lem:lift}
If \(w\ge 2k\) and no refutation has width at most \(w\), there is
a degree-\(2\floor{w/2}\) pseudoexpectation satisfying all equations
exactly.
\end{lemma}
\begin{proof}
Put \(d=\floor{w/2}\), and restrict all derivations to width at most \(w\).
Two derived values for \(x^S\) must agree. Otherwise concatenate the
two derivations and multiply their last lines to derive \(1=-1\).
For \(|S|\le2d\), set
\[
   L(x^S)=
    \begin{cases}
        a &\text{if \(x^S=a\) is derivable},\\
        0 &\text{if neither sign is derivable}.
    \end{cases}
\]
Extend linearly. In particular \(L(1)=1\).

On sets of size at most \(d\), write \(A\sim B\) if
\(L(x^{A\sd B})\ne0\). The identity gives reflexivity and symmetry is
immediate. If \(A\sim B\) and \(B\sim C\), multiplying the derived
equations gives
\[
        L(x^{A\sd C})=L(x^{A\sd B})L(x^{B\sd C}).
\]
The new line has width at most \(2d\), proving transitivity and
consistency of the signs. For each equivalence class \(E\), choose a
representative \(A_E\) and a unit vector \(e_E\), with different classes
orthogonal. Associate to \(A\in E\) the vector
\(v_A=L(x^{A\sd A_E})e_E\). For two sets in the same class the product
rule just proved gives \(\langle v_A,v_B\rangle=L(x^{A\sd B})\).
For sets in different classes both sides vanish. This realizes the whole
moment matrix as a Gram matrix.

Finally, whenever \(|B|,|B\sd F_a|\le2d\), multiplication by equation
\(a\) takes a derivation of \(x^B=b\) to one of \(x^{B\sd F_a}=b b_a\)
and conversely. The two characters are therefore both determined or both
undetermined, and \(L(x^{B\sd F_a})=b_aL(x^B)\) in either case.
This covers all monomials \(x^B\) of degree at most \(2d-k\) as
multipliers. Linearity finishes the proof.
\end{proof}

\subsection{Keeping track of cancellations}

Unfold a line into a derivation tree by giving each use of a premise
its own copy of the subtree proving it. Label the line by the set
\(U\subseteq[m]\) of input indices occurring an odd number of times
among the leaves. Thus a shared premise used in both branches contributes
twice, once through each branch. Equivalently, input \(a\) has label
\(\{a\}\), the identity has label \(\varnothing\), and multiplying
lines with labels \(A,C\) gives label \(A\sd C\). Put
\[
 d_U(i)=|\{a\in U:i\in F_a\}|,\qquad
 \partial U=\{i:d_U(i)\text{ is odd}\},\qquad b_U=\prod_{a\in U} b_a .
\]
By induction the line reads \(x^{\partial U}=b_U\). Its width is
\(|\partial U|\), which may be much smaller than \(|U|\). We always
use the actual label, even if the same equation has a shorter derivation.

\begin{proposition}\label{prop:width}
For some \(0<\eta_k<1\), let \(w=\floor{\eta_k R}\). If \(\Delta\ge1\)
and \(w\ge2k\), then with probability at least \(3/4\) over the supports,
every label in every derivation of width at most \(w\) satisfies
\[
                 \partial U=\varnothing\quad\Longrightarrow\quad
                 U=\varnothing .
\]
This probability tends to one if \(R\to\infty\).
\end{proposition}

A nonempty label with empty boundary is an \emph{even cover}. Feige's
hypergraph Moore conjecture~\cite{Feige} concerns how small an even cover
one can guarantee at a given density. Guruswami, Kothari and Manohar
\cite[Theorem~8.2]{GKM} used Kikuchi matrices to obtain a bound within polylogarithmic
factors in the density. Hsieh, Kothari and Mohanty~\cite[Theorem~1.2]{HKM}
reduced this loss to one logarithm. The full bound was proved independently
in~\cite[Theorem~1.2]{BKN} and~\cite[Theorem~1.1]{SHM}. Here the issue is
whether one can assemble an even cover while keeping \emph{all} intermediate
boundaries small.

\begin{proof}[Proof of Theorem~\ref{thm:exact} from Proposition~\ref{prop:width}]
On the event of the proposition, a line with empty boundary has sign
\(b_\varnothing=1\) for every choice of signs. Thus Lemma~\ref{lem:lift}
applies to each \(b\), on the same event. As \(R\to\infty\),
\(2\floor{w/2}\ge(\eta_k/2)R\) eventually.

There is also a literal probability interpretation on each \(F_a\).
For \(y\in\{-1,1\}^{F_a}\) the polynomial
\(2^{-k}\prod_{i\in F_a}(1+y_i x_i)\) is an assignment indicator. It
equals its own square and has degree \(k\le\floor{w/2}\), so its moment
is nonnegative. These moments sum to one, and the total mass on violating
assignments is \(L((1-b_a x^{F_a})/2)=0\).
\end{proof}

\subsection{A cut in the graph of double occurrences}

The boundary method of Ben-Sasson and Wigderson~\cite[Sections~5 and~6]{BSW},
as applied to XOR in~\cite[Theorem~11]{Sch}, exploits variables that occur
only once. We keep the following three pieces of information about \(U\).
Write
\[
        s(U)=|\{i:d_U(i)=1\}|,\qquad
        q(U)=\sum_{i=1}^n\max\{d_U(i)-2,0\}.
\]
The \emph{pairing graph} \(G(U)\) has vertex set \(U\). Each \(i\)
with \(d_U(i)=2\) gives an edge between its two equations, with parallel
edges counted separately. Thus \(s(U)\le|\partial U|\), while \(q(U)\)
counts occurrences beyond the second and is monotone under inclusion.

For \(w\ge1\), let \(\mathcal C_w\) consist of the multigraphs \(G\)
in which every set \(B\) of more than \(w\) vertices has a cut
\begin{equation}\label{eq:cut}
    J\subset B,\qquad |B|/3\le |J|\le 2|B|/3,\qquad
    |E_G(J,B\setminus J)|\le32w .
\end{equation}
The constant \(32\) leaves slack in the first moment estimate below.
This property passes to subgraphs. In applying it to \(G(U)\) we always
cut \(G(U)[B]\). Recomputing the multiplicities on \(B\) can create edges.

For example, suppose a variable occurs in all three equations \(a,b,c\).
Multiplying the lines labeled \(\{a,c\}\) and \(\{b,c\}\) gives label
\(\{a,b\}\). The variable cancels on each of the three lines. It gives
an edge \(ab\) in \(G(\{a,b\})\) but no edge in \(G(\{a,b,c\})\).
The extra occurrence in \(c\) is visible in \(q(\{a,b,c\})\). This
is precisely the information we need when a crossing edge fails to
contribute to the width of a premise.

\begin{figure}[htbp]
\centering
\begin{tikzpicture}[
    x=1cm,y=1cm,font=\small,
    box/.style={draw=black!42,rounded corners=2pt,fill=white,
       minimum height=6.3mm,minimum width=15mm,inner sep=2pt},
    pathbox/.style={box,draw=inkblue,fill=inkblue!6,text=inkblue},
    chosen/.style={draw=inkblue,line width=.95pt,->,>=stealth},
    other/.style={draw=black!55,line width=.6pt,->,>=stealth},
    point/.style={circle,minimum size=5.3mm,inner sep=0pt,
       draw=black!48,fill=white},
    occurrence/.style={point,fill=inkblue,draw=inkblue,text=white}]
  \node[font=\small\bfseries] at (3.4,5.35) {(a) Tracing back to a premise};
  \node[font=\small\bfseries] at (11.45,5.35) {(b) A crossing variable \(i\)};
  \draw[black!22] (7.25,0.04) -- (7.25,5.6);

  \node[pathbox] (s) at (3.85,4.43) {\(S\ (6)\)};
  \node[pathbox] (a) at (2.4,2.99) {\(A\ (5)\)};
  \node[box] (c) at (5.3,2.99) {\(C\ (1)\)};
  \node[pathbox,fill=inkblue,text=white] (d) at (.97,1.52) {\(D\ (3)\)};
  \node[box] (e) at (3.84,1.52) {\(E\ (2)\)};
  \draw[chosen] (s) -- (a);
  \draw[other] (s) -- (c);
  \draw[chosen] (a) -- (d);
  \draw[other] (a) -- (e);
  \node at (3.4,.63) {\(S=A\sd C,\quad A=D\sd E\)};
  \node[font=\footnotesize] at (3.4,.09) {Weights in parentheses are \(|B\cap H|\) for label \(H\).};

  \draw[fill=black!2,draw=black!48,rounded corners=3pt]
          (8.12,1.38) rectangle (14.73,4.84);
  \draw[fill=inkblue!6,draw=inkblue,densely dashed,rounded corners=3pt]
          (8.38,.04) rectangle (11.24,4.62);
  \draw[black!48] (8.38,1.38)--(11.24,1.38);
  \node[text=inkblue] at (9.81,4.27) {\(J=B\cap D\)};
  \node at (13.08,4.27) {\(B\setminus D\)};
  \node[fill=white,inner sep=1pt] at (14.07,1.38) {\(S=B\)};
  \node[text=inkblue,fill=white,inner sep=1pt] at (8.38,.63) {\(D\)};
  \foreach \l/\r/\y in {1/4/3.58,2/5/2.78}{
    \node[point] at (9.81,\y) {\l};
    \node[point] at (13.08,\y) {\r};}
  \node[occurrence] (u) at (9.81,1.98) {3};
  \node[occurrence] (v) at (13.08,1.98) {6};
  \draw[inkblue,line width=1.1pt] (u) -- node[pos=.60,above,inner sep=2pt]{\(i\)} (v);
  \node[occurrence] (x) at (9.81,.63) {7};
  \node[anchor=west,inner sep=1pt] (label) at (11.68,.63) {\(7\in D\setminus S\)};
  \draw[black!55,line width=.45pt] (x.east) -- ([xshift=-2pt]label.west);
\end{tikzpicture}
\caption{How one crossing variable contributes to \(q\) in
Lemma~\ref{lem:first}. Arrows lead to premises. Take \(S=B=\{1,\ldots,6\}\),
\(D=\{1,2,3,7\}\), \(E=\{4,5\}\) and \(C=\{6,7\}\).
The blue path reaches \(A\) of weight \(5>2|B|/3\), then its
balanced premise \(D\). Filled circles mark the equations containing
\(i\). The edge \(\{3,6\}\) crosses the cut in \(G(S)\). For \(i\) to
cancel in \(D\), it needs another occurrence outside \(S\), here at
\(7\in A\cap C\). This example shows the local mechanism for one edge.
The full failure in~\eqref{eq:cut} would require more than \(32w\) crossing edges
for every balanced cut.}
\label{fig:third}
\end{figure}
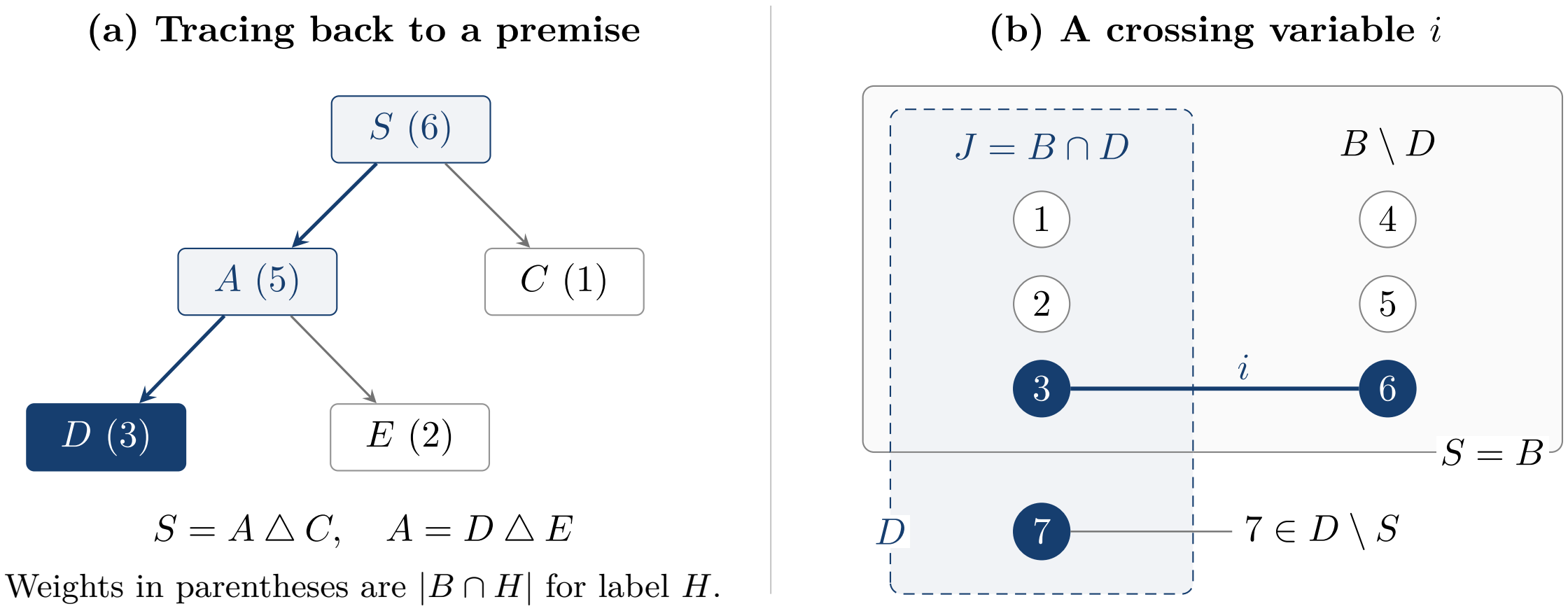

\begin{lemma}[First failed cut]\label{lem:first}
In a derivation of width at most \(w\ge1\), suppose \(S\) is the first
label with \(G(S)\notin\mathcal C_w\). Then \(S=A\sd C\) for two
premise labels \(A,C\), and some strictly earlier label \(D\) satisfies
\[
                       q(A\cup C\cup D)>31w .
\]
\end{lemma}
\begin{proof}
An input has only one vertex, so the exceptional line is a product.
Fix \(B\subseteq S\) witnessing failure of~\eqref{eq:cut} and write
\(b=|B|>w\). We first find an earlier label containing a balanced
fraction of \(B\). Give a line labeled \(H\) weight \(|B\cap H|\).
The weight of a product is at most the sum of the weights of its premises
since \(H_1\sd H_2\subseteq H_1\cup H_2\).

Starting at \(S\), move to a premise of weight greater than \(2b/3\)
whenever possible. The line number decreases, and the current weight
always exceeds \(2b/3\). Since \(b\ge2\), no input has this weight.
When we stop, both premises have weight at most \(2b/3\), and one has
weight greater than \(b/3\). Call its label \(D\). The set
\(J=B\cap D\) is balanced even though \(D\) need not be contained in \(S\).

More than \(32w\) edges of \(G(S)[B]\) cross this cut. Consider the
variable \(i\) of one such edge. Its only two occurrences in \(S\)
are its endpoints, one in \(J=B\cap D\) and one in \(B\setminus D\).
Thus \(d_{S\cap D}(i)=1\), and
\[
            d_D(i)=1+d_{D\setminus S}(i).
\]
If \(i\notin\partial D\), the left side is even. Hence the second
term on the right is odd and at least one. This gives
\(d_{S\cup D}(i)=2+d_{D\setminus S}(i)\ge3\), as illustrated in
Figure~\ref{fig:third}.

Distinct crossing edges represent distinct variables, including
parallel edges. At most \(|\partial D|\le w\) are exceptions, so
\(q(S\cup D)>32w-w=31w\). Since \(S\subseteq A\cup C\), monotonicity
of \(q\) gives the claim.
\end{proof}

Passing to \(A\cup C\cup D\) preserves the third occurrences and
lets us count the witness using only graphs from before the failure.

\begin{lemma}[Unions of earlier labels]\label{lem:union}
Let \(U=\bigcup_{j=1}^p U_j\), where \(1\le p\le3\),
\(|\partial U_j|\le w\) and \(G(U_j)\in\mathcal C_w\) for every \(j\).
Then \(s(U)\le3w\). The graph \(G(U)\) has a coloring with at most
seven colors and at most \(3w\) edges between colors, in which each
color induces a graph in \(\mathcal C_w\).
\end{lemma}
\begin{proof}
Color each index \(a\in U\) by its nonempty membership set
\(\{j:a\in U_j\}\). There are at most \(2^3-1\) colors.
A singleton in \(U\) lies in some \(\partial U_j\). If an edge joins
two colors, some \(U_j\) contains exactly one of its endpoints. As its
variable has exactly two occurrences in the whole union, it too lies in
\(\partial U_j\). Both counts are bounded by \(\sum_j|\partial U_j|\).

For a fixed color choose one member \(j\) of its membership set. Every
vertex of that color belongs to \(U_j\). Each variable giving an edge
inside the color still occurs exactly twice in \(U_j\). The color thus
induces a subgraph of \(G(U_j)\), as required.
\end{proof}

\section{Counting the sets that can occur in a derivation}\label{sec:count}

We now prove Proposition~\ref{prop:width}. The last two lemmas let us
count sets of indices without enumerating proofs. We will stop a derivation
as soon as a label either grows too large or loses the cut property.
A large label requires a large union of two earlier labels. A failed
cut requires a union of at most three with many third occurrences.
In both cases the union admits the coloring of Lemma~\ref{lem:union}.

\subsection{The cost of counting all sets}

Independently order the \(k\) variables of each support uniformly.
A set of \(t\) indices now has \(kt\) labeled slots. Write
\((n)_j=n(n-1)\cdots(n-j+1)\). A specified assignment of names
from \([n]\) to the slots has probability \((n)_k^{-t}\) if legal
and zero otherwise. Since \(n\ge k\), \(n-k+1\ge n/k\), so either
probability is at most \((k/n)^{kt}\).

Here is a quick estimate that shows where the logarithm enters.
Suppose \(t\le n\) and there are at most \(w\) singleton variables.
The number \(v\) of different variables is at most \((kt+w)/2\).
Mark the first occurrence of each variable, name the marked slots, and
direct every other slot to its first occurrence. For fixed \(v\) this
costs at most \(2^{kt}n^v(kt)^{kt-v}\). After multiplying by
\(\binom mt(k/n)^{kt}\) and summing over \(v\), the expected number
of such sets is at most
\begin{equation}\label{eq:plain}
  C_k^t(m/t)^t(t/n)^{(kt-w)/2}
   = [C_k(t/R)^\alpha]^t(n/t)^{w/2}.
\end{equation}
We used \(\binom uj\le(\e u/j)^j\), which follows from
\(\binom uj(j/u)^j\le(1+j/u)^u\le\e^j\) for \(1\le j\le u\).

At \(t\asymp R\) and \(\Delta\to\infty\),
\(\log(n/t)=\alpha^{-1}\log\Delta+O_k(1)\). Thus this estimate only
absorbs the singleton factor into a constant to the power \(t\) when
\(w\log\Delta=O_k(t)\). Increasing \(t\) to compensate makes the base
\(C_k(t/R)^\alpha\) grow. The expensive step in the encoding is giving
every unmarked occurrence \(kt\) possible partners. Most of these
occurrences belong to pairs when \(s(U)\) and \(q(U)\) are small.

\subsection{Encoding pairs by recursive cuts}

A partial matching of the slots defines a multigraph on the \(t\)
indices by joining the vertices of each matched pair. We count just the
matching, leaving the choice of variable names to the next step.

\begin{lemma}\label{lem:match}
For \(t\ge w\ge1\), the number of partial matchings of \(p\) pairs whose
graph admits the coloring in Lemma~\ref{lem:union} is at most
\begin{equation}\label{eq:matching}
                    C_k^t(t/w)^t w^p .
\end{equation}
Without the graph condition the bound \(C_k^t t^p\) holds at every
\(t\ge1\). Both bounds include the choice of matched slots.
\end{lemma}
\begin{proof}
For the unrestricted count, choose a subset of slots in at most \(2^{kt}\)
ways. Match its first remaining slot to any other remaining slot, remove
both and repeat. There are at most \(kt\) choices at each of \(p\) steps.

For the restricted count, an encoding need not be unique. It suffices
that every admissible matching has an encoding and that the encoding
specifies all its pairs.

\paragraph{Assigning vertices to blocks.}
Choose the colors in at most \(7^t\) ways. Split each nonempty color
class recursively by~\eqref{eq:cut} until all blocks have size at most
\(w\). Any nonroot leaf has more than \(w/3\) vertices because its
parent had more than \(w\). There are at most seven root leaves, so
the number \(f\) of leaves is at most \(3t/w+7\le10t/w\).

The coloring fixes the nonempty colors and hence the number and order
of the trees. Order the two children at each split arbitrarily. Record
the forest in preorder, with one bit per node distinguishing a leaf
from an internal node. The code is uniquely decodable. A leaf ends
its subtree, and an internal node calls for two subtrees in succession.
Parsing one complete tree thus locates the start of the next.
A full binary tree with \(a\) leaves has \(a-1\) internal nodes, so
the forest has fewer than \(2f\) nodes. There are at most \(2^{2t}\)
possible strings since \(f\le t\). Number the leaves in traversal order
and assign each vertex to a leaf, at cost at most \((10t/w)^t\).
Every internal block is the union of its descendant leaves.
Discard assignments that violate colors or balance.

\paragraph{Where to specify a pair.}
First specify pairs between different colors. Within each tree a pair
is specified at the unique split separating its endpoints or, if
there is no such split, inside their common leaf. At a split of a block
of size \(a>w\) there are at most \(32w\) pairs to specify.
For a given number \(j\) of pairs, choose \(j\) slots on each side and
a bijection between them. Ignoring previously used slots only enlarges
the bound. For \(j\ge1\) the number of choices is at most
\[
 \binom{ka}{j}^{\!2}j!
 \le (\e^2 k^2a^2/j)^j
 = w^j\exp\!\left(j\log(\e^2 k^2)+2j\log(a/w)+j\log(w/j)\right).
\]
The last exponent is at most \(C_k w(1+\log(a/w))\), using
\(j\le32w\) and \(x\log(1/x)\le1/\e\) for \(x>0\).
This also bounds the cost after factoring out \(w^j\) for \(j=0\).
For the between-color pairs use \(a=t\), \(j\le3w\) and orient pairs
by color order. Their two endpoint sets and a bijection give the same
bound. In a leaf of size \(a\) choose the matched slots and apply the
unrestricted argument with at most \(kw\) choices per partner.

\paragraph{Summing the costs.}
For fixed pair counts at the splits and fixed subsets of matched slots
in the leaves, the powers of \(w\) multiply to \(w^p\). The leaf subset
choices and the factors \(k\) per leaf pair together cost at most
\(2^{kt} k^{kt/2}\). There are at most \(32w+1\) choices for each
split count, including the between-color count. Its logarithm is
\(O(w)\), absorbed in the exponent above.

To sum that exponent, divide \(w(1+\log(a/w))\) equally among the \(a\)
vertices in each internal block. Upwards along the path of a vertex
the block size increases by a factor of at least \(3/2\) per split.
Since \((1+\log x)/x\) decreases on \([1,\infty)\), a vertex receives at most
\[
           \sum_{j\ge0}(1+j\log(3/2))(2/3)^j=O(1).
\]
The between-color contribution is at most \(O_k(t)\) since
\(1+\log(t/w)\le t/w\). The total exponential factor is \(C_k^t\).
Including the leaf assignment cost proves~\eqref{eq:matching}.
\end{proof}

\subsection{Accounting for higher multiplicities}

\begin{lemma}\label{lem:firstmoment}
For \(1\le w\le\min(t,n)\), let \(N_w(t,s,q)\) count sets \(U\)
of size \(t\) with \(s(U)=s\), \(q(U)=q\) whose graph admits the
coloring in Lemma~\ref{lem:union}. Then
\begin{equation}\label{eq:firstmoment}
 \E N_w(t,s,q)\le
 [C_k(w/R)^\alpha]^t (n/w)^{(s-q)/2}(t/w)^{2q}.
\end{equation}
Setting \(w=t\le n\) gives the estimate for all sets with these parameters.
\end{lemma}
\begin{proof}
Fix the number \(p\) of variables occurring twice and the number \(g\)
occurring at least three times. Let the latter occupy \(h\) slots.
Then
\[
     kt=s+2p+h,\qquad q=h-2g,\qquad g\le q,\qquad h-g\le2q.
\]
The last two inequalities follow from \(h\ge3g\).

Choose the \(t\) equations, then mark the three types of slots in at most
\(3^{kt}\) ways. Encode the pairs by Lemma~\ref{lem:match}. Partition
the \(h\) high-multiplicity slots into \(g\) classes by marking the first
slot of each class and specifying this slot for each remaining member.
There are at most \(2^h(kt)^{h-g}\) choices. Now give names to the
singletons, pairs and classes in at most \(n^{s+p+g}\) ways. Using the
probability of a slot assignment, the contribution for these parameters
is bounded by
\begin{align*}
 &C_k^t (m/t)^t(t/w)^t w^p t^{h-g} n^{s+p+g-kt}\\
 &\qquad= C_k^t(m/w)^t(w/n)^{p+h-g}(t/w)^{h-g}\\
 &\qquad= [C_k\Delta(w/n)^\alpha]^t
                 (n/w)^{(s-q)/2}(t/w)^{h-g}.
\end{align*}
Here \(kt-s-p-g=p+h-g=(kt-s+q)/2\). Use
\(\Delta(w/n)^\alpha=(w/R)^\alpha\) and \(h-g\le2q\).
The at most \((kt+1)^3\) choices of \(p,g,h\) can be absorbed by
increasing \(C_k\). When \(w=t\), one color suffices because there
is no set of more than \(w\) vertices.
\end{proof}

In the first line the factor \((t/w)^t\) from the leaf assignments
combines with \((m/t)^t\) to give \((m/w)^t\). This cancellation is why
the gain on pairs survives the cost of describing the cuts. Higher
multiplicities still cost \((t/w)^{2q}\), but they also save a factor
\((w/n)^{q/2}\) in variable names.

\subsection{Stopping at the first exceptional line}

\begin{proof}[Proof of Proposition~\ref{prop:width}]
Let \(w=\floor{\eta_k R}\ge2k\), \(\rho=n/w\) and
\(T=\ceil{w\log \rho}\). Our target is to keep each label below size
\(T\) and its graph in \(\mathcal C_w\).
Enlarge \(C_k\) in~\eqref{eq:firstmoment} to absorb at most \((kt+1)^2\)
choices of \(s,q\) for a fixed \(t\). Choose \(0<\eta_k<1\) so small that
\[
 C_k(w/R)^\alpha\le\e^{-8},\qquad \rho\ge\e,\qquad
                 (6\log \rho)^2\le \rho^{1/4}.
\]
This is possible since \(\rho\ge1/\eta_k\) and \((\log \rho)^2/\rho^{1/4}\to0\).
Since \(w\log \rho\ge1\), rounding up gives \(T\le2w\log \rho\).
For \(w\le t\le3T\) this implies
\((t/w)^{2q}\le(6\log \rho)^{2q}\le \rho^{q/4}\).
Thus for fixed \(t\) in this interval the sum of the first moments
over any nonempty range of parameters is at most
\begin{equation}\label{eq:window}
          \e^{-8t}\max_{s,q} \rho^{s/2-q/4},
\end{equation}
where the maximum is over that range.

Exclude the following three types of sets \(U\), writing \(t=|U|\).
For the first two types we require the coloring of Lemma~\ref{lem:union}.
\begin{enumerate}
\item \(T\le t\le3T\) and \(s(U)\le3w\). Since \(w\log \rho\le T\),
the bound in~\eqref{eq:window} is at most
\(\exp(-8t+3T/2)\le\e^{-6t}\).
\item \(w\le t\le3T\), \(s(U)\le3w\) and \(q(U)>31w\).
Here \(s/2-q/4<0\), giving at most \(\e^{-8t}\).
\item \(1\le t<T\), \(G(U)\in\mathcal C_w\) and
\(\partial U=\varnothing\). Now \(s(U)=0\) and one color suffices.
For \(t\ge w\) use~\eqref{eq:window} to get \(\e^{-8t}\).
For \(t<w\le n\), Lemma~\ref{lem:firstmoment} applies with cutoff \(t\).
The factor \((n/t)^{-q/2}\) is at most one. Since \(t<w\) and
\(\alpha>0\), our choice of \(\eta_k\) gives
\[
      [C_k(t/R)^\alpha]^t\le [C_k(w/R)^\alpha]^t\le\e^{-8t}.
\]
\end{enumerate}
The probability of any such set is at most the sum of their expected
counts, at most \(3\sum_{t\ge1}\e^{-6t}<1/4\).
If \(R\to\infty\), then \(w\to\infty\). Each fixed \(t\) eventually
occurs only in the last case, where its bound tends to zero. The
geometric bound makes the tail beyond any fixed cutoff uniformly small.

Suppose all three types are absent. In any derivation of width at most
\(w\), consider the first label \(S\) of size at least \(T\) or with
\(G(S)\notin\mathcal C_w\), if one exists. It is a product with premises
\(A,C\). Both have size below \(T\) and satisfy the cut condition.
If \(|S|\ge T\), then \(T\le|A\cup C|<2T\). Lemma~\ref{lem:union}
produces a set of the first type.
Otherwise \(G(S)\notin\mathcal C_w\) and \(|S|>w\).
Lemma~\ref{lem:first} supplies a strictly earlier label \(D\), so
\(|D|<T\) and \(G(D)\in\mathcal C_w\) as well.
The union \(A\cup C\cup D\) contains \(S\), has size less than \(3T\)
and has \(q>31w\). Lemma~\ref{lem:union} makes it a set of the second type.

Thus no exceptional line exists. A nonempty label with empty boundary
would now give the third type. All the exclusions concern the supports
alone, so this argument works at once for every derivation and all signs.
\end{proof}

\section{Encoding the objective by Kikuchi matrices}\label{sec:matrices}

For the upper bound the signs are random. Fix a level
\(k\le\ell\le n/4\) and assume \(m\ge n\).
The aim is to show that all degree-\(2\ell\) pseudoexpectations give
small values to \(V\) when \(m\) is a sufficiently large constant
times \(n^{k/2}/\ell^\alpha\). The right matrix representation depends
on the parity of \(k\).

\subsection{Why normalize the rows?}

Index rows by the \(N=\binom n\ell\) subsets of size \(\ell\), and let
\(v_S=x^S\). A signed undirected edge \(ST\) of sign \(\sigma\)
contributes \(2\sigma x^{S\sd T}\) to \(v^\top A v\), where \(A\) is
the signed adjacency matrix. Each edge contributes once to each symmetric
entry. Parallel edges, including edges with opposite signs, keep their
individual identities.

A row may support many more moves than the average row. Bounding
\(v^\top A v\) by \(N\|A\|_{\op}\) makes the certificate sensitive to
these exceptional rows. Instead use a diagonal matrix \(G\) dominating
the unsigned degrees, a positive constant \(d_0\) and the normalization
\begin{equation}\label{eq:normalize}
       \Gamma=G+d_0 I_N,\qquad H=\Gamma^{-1/2}A\Gamma^{-1/2}.
\end{equation}
Lemma~\ref{lem:monotone} verifies this degree bound for both
constructions below. For any real vector \(y\), counting each
undirected edge once with multiplicity gives
\[
   |y^\top A y|\le\sum_{ST\text{ edge}}(y_S^2+y_T^2)
             \le y^\top G y .
\]
Putting \(y=\Gamma^{-1/2}z\) gives \(|z^\top H z|\le\|z\|^2\),
hence \(\|H\|_{\op}\le1\). We will exploit sign cancellation to
improve this estimate. In general,
\(\|H\|_{\op}\Gamma\pm A\succeq0\) by congruence. Substituting \(v\)
produces sums of squares of degree at most \(2\ell\) and uses only
\(v^\top\Gamma v=\tr G+Nd_0\). Thus the price of normalization in
the certificate depends on the trace of the chosen diagonal. In the trace
calculation the denominator at a row pays for the moves already known
there, while \(d_0\) pays for moves using new equations.

The matrices and the rule for retaining edges below are those of
Schmidhuber and Hastings~\cite[Eq.~(6.1) and Section~9.2]{SH}.
We give all counts in the model with exactly \(m\) independent equations.
Write \(r=\floor{k/2}\). At both parities a move is built from sets
\(C_a\) of size \(2r\), called residuals. An index \(a\) is \emph{legal}
at \(S\) if \(|C_a\cap S|=r\), precisely the condition for
\(S\sd C_a\) to have size \(\ell\).

\subsection{Even arity}

Let \(k=2r\) and \(C_a=F_a\). For each legal index \(a\) at \(S\),
join \(S\) to \(T=S\sd C_a\) with sign \(b_a\).
The index stays legal at \(T\), and toggling \(C_a\) again returns
to \(S\). Count this undirected edge only once. Put \(G_{SS}\) equal
to the number of legal indices, the full unsigned degree.

For each index the number of legal starting rows is
\[
    P_1=\binom{2r}{r}\binom{n-2r}{\ell-r}.
\]
There are \(P_1/2\) undirected edges because the involution has no
fixed point. Every such edge represents the character \(x^{F_a}\).
Consequently
\begin{equation}\label{eq:evenrep}
 v^\top A v=mP_1 V,\qquad
 \tr G=mP_1,\qquad d_0:=mP_1/N .
\end{equation}
By symmetry \(P_1/N\) is also the probability of legality of a random
index at any fixed row. Its exact value is
\[
        \frac{P_1}{N}=\binom{2r}{r}
              \frac{(\ell)_r(n-\ell)_r}{(n)_{2r}}
              \asymp_k(\ell/n)^r .
\]
Here and below, for fixed \(j\) and \(a\ge j\), each factor of
\((a)_j\) is between \(a/j\) and \(a\) when \(j>0\).
In particular \(d_0\asymp_k m(\ell/n)^r\).

\subsection{Odd arity and the common root}\label{sec:odd}

When \(k=2r+1\), no two rows can have symmetric difference \(F_a\),
since the difference always has even size. Choose a root \(u_a\)
uniformly in \(F_a\), independently across indices, and put
\(C_a=F_a\setminus\{u_a\}\). Each admissible pair \((u_a,C_a)\)
has probability
\[
      \frac{1}{k\binom nk}=\frac{1}{n\binom{n-1}{2r}} .
\]
Equivalently, choose the root uniformly from \([n]\) and then the
residual uniformly subject to avoiding that root.

To see which pairs of equations to use, write
\begin{equation}\label{eq:group}
      mV=\sum_{u=1}^n x_uY_u,\qquad
      Y_u=\sum_{a:u_a=u} b_a x^{C_a}.
\end{equation}
Cauchy--Schwarz bounds \((mV)^2\) by \(n\sum_u Y_u^2\).
In this sum each pair of distinct indices \(a,c\) with a common root
contributes \(2b_ab_c x^{C_a\sd C_c}\). We represent terms with
disjoint residuals by edges and bound the others separately.

\paragraph{The full graph.}
Let \(\pair_u(S)=\{a:u_a=u,\ |S\cap C_a|=r\}\). For each unordered
pair \(\{a,c\}\subseteq\pair_u(S)\) with \(C_a\cap C_c=\varnothing\),
join \(S\) to
\[
                     T=S\sd C_a\sd C_c
\]
with sign \(b_ab_c\). Disjointness ensures that both residuals still
meet \(T\) in \(r\) points. As before the reverse move gives the same
undirected edge.

Let \(Q\) count unordered pairs of distinct indices having the same root and
disjoint residuals. For each such pair a legal starting row chooses
\(r\) points from each residual and \(\ell-2r\) from their complement.
Thus the pair gives \(P_2/2\) undirected edges, where
\begin{equation}\label{eq:p2}
 P_2=\binom{2r}r^{\!2}\binom{n-4r}{\ell-2r},\qquad
 \frac{P_2}N=\binom{2r}r^{\!2}\frac{(\ell)_{2r}(n-\ell)_{2r}}{(n)_{4r}}
       \asymp_k (\ell/n)^{2r}.
\end{equation}
The roots agree with probability \(1/n\). Given agreement and the
first residual, the second must avoid those \(2r\) points, so
\begin{equation}\label{eq:Q}
  \E Q=\binom m2\,\frac1n\,
          \frac{\binom{n-1-2r}{2r}}{\binom{n-1}{2r}}
         \asymp_k m^2/n .
\end{equation}
The ratio is bounded below by a positive constant depending only on
\(k\), since \(n\ge4k\).

\paragraph{Choosing the diagonal.}
For a fixed root and row the expected number of legal indices is
controlled by
\[
                 \mu=\frac mn(\ell/n)^r .
\]
Indeed, writing \(s=|S\setminus\{u\}|\), we have
\begin{equation}\label{eq:legality}
 \Pr[a\in\pair_u(S)]
 =\frac1n\,\frac{\binom sr\binom{n-1-s}{r}}{\binom{n-1}{2r}}
 \lesssim_k \frac1n(\ell/n)^r .
\end{equation}
Hence \(\E|\pair_u(S)|\lesssim_k\mu\). We take \(d_0\) equal to
the expected average degree of the full graph. By~\eqref{eq:p2}
and~\eqref{eq:Q},
\begin{equation}\label{eq:oddscale}
                d_0:=\frac{P_2}N\E Q\asymp_k n\mu^2.
\end{equation}

\paragraph{Retaining edges.}
A single legal index at \(S\) might have many partners. In the trace,
once we select an index used an odd number of times, we would like it
to determine its partner. Retain a full edge with root \(u\), indices
\(\{a,c\}\) and rows \(S,T\) exactly when
\begin{equation}\label{eq:retain}
              \pair_u(S)=\pair_u(T)=\{a,c\}.
\end{equation}
Use these edges for \(A\). The test at both ends respects the symmetry
of the matrix. For \(G_{SS}\), count the roots \(u\) at which
\(\pair_u(S)\) contains \emph{some} pair with disjoint residuals,
even if none of the corresponding edges is retained. This is the
diagonal in~\cite[Eqs.~(9.3)--(9.6)]{SH}.

\begin{figure}[htbp]
\centering
\begin{tikzpicture}[x=0.64cm,y=0.66cm,body/.style={font=\small},
 on/.style={fill=inkblue,text=white},off/.style={draw=black!42,text=black!70},
 slot/.style={minimum size=0.52cm,inner sep=0pt,font=\small}]
 \foreach \x in {1,...,6}{
    \node[slot,off] at (\x,1) {\x};
    \node[slot,off] at (10+\x,1) {\x};}
 \foreach \x in {1,3,5}{\node[slot,on] at (\x,1) {\x};}
 \foreach \x in {2,4,5}{\node[slot,on] at (10+\x,1) {\x};}
 \node[body] at (3.5,2.1) {\(S=\{1,3,5\}\)};
 \node[body] at (13.5,2.1) {\(T=\{2,4,5\}\)};
 \draw[<->,thick] (6.85,1)--node[above,body]{\(a,c\)}(10.15,1);
 \node[body] at (3.5,-0.2) {\(\pair_u(S)=\{a,c\}\)};
 \node[body] at (13.5,-0.2) {\(\pair_u(T)=\{a,c,f\}\)};
\end{tikzpicture}
\caption{A deleted edge at \(k=3\). Three indices at root \(u=7\)
have residuals \(C_a=\{1,2\}, C_c=\{3,4\}, C_f=\{2,6\}\).
Filled positions belong to the row. The move switches one point in
each of \(C_a,C_c\). This makes \(f\) legal at \(T\), so the edge fails
the second test in~\eqref{eq:retain}. Both rows still count \(u\)
in their diagonals.}\label{fig:pair}
\end{figure}
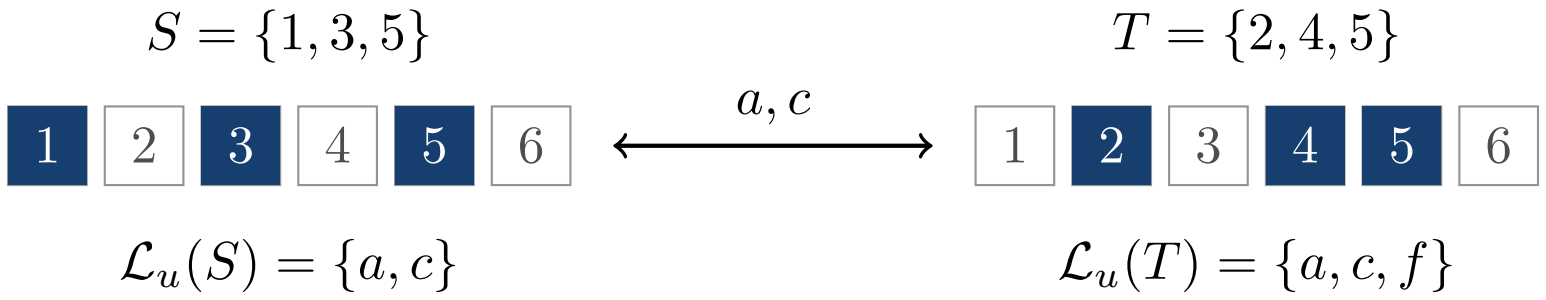

\paragraph{Restricting the index set.}
The trace argument adds equations as their indices first appear.
For \(P\subseteq[m]\), let
\[
  \pair^P(S)=\{a\in P: |S\cap C_a|=r\},\qquad
  \pair_u^P(S)=\{a\in\pair^P(S):u_a=u\}
\]
where the second set is used only for odd \(k\).
For even \(k\) set \(G_{SS}(P)=|\pair^P(S)|\). For odd \(k\) put
\[
 G_{SS}(P)=\big|\{u:\text{some distinct }a,c\in\pair_u^P(S)
                           \text{ have } C_a\cap C_c=\varnothing\}\big|.
\]
The graph on \(P\) has the same rows as the original graph. Use only
indices in \(P\), applying~\eqref{eq:retain} with \(\pair_u^P\) at
both ends. In particular, \(G_{SS}([m])=G_{SS}\).
The parameters \(N,P_1,P_2\) depend only on \(n,k,\ell\), and we
always compute \(d_0\) and, when applicable, \(\mu\) at the full
sample size \(m\), even for \(P=\varnothing\).

\begin{lemma}\label{lem:monotone}
For \(P\subseteq P'\subseteq[m]\), the unsigned degree at \(S\) in
the graph on \(P\) is at most \(G_{SS}(P)\le G_{SS}(P')\).
An edge on \(P'\) using only indices in \(P\) is also present on \(P\).
At odd arity a row and one index determine at most one retained incident
edge using that index.
\end{lemma}
\begin{proof}
For even \(k\) each legal index supplies exactly one incident edge,
independently of the others. For odd \(k\), at most one retained edge
at \(S\) uses a given root by~\eqref{eq:retain}, and the index specifies
the root. Its root contributes one to \(G_{SS}(P)\). Enlarging \(P\)
preserves each disjoint pair and thus every counted root. If an old pair is the entire legal set at both ends after
insertion, it was already the entire legal set at both ends before.
\end{proof}

The distinction between the diagonal and the retained degree is essential
when we expose indices gradually. In Figure~\ref{fig:pair}, adding \(f\)
can lower the retained degree. A denominator based on that degree could
therefore increase the weight assigned to an earlier step.

\section{A trace bound at large levels}\label{sec:walks}

The following estimate is the spectral input to the upper bound. It uses
the actual row count to extend the single-index and paired trace arguments
of~\cite[Theorems~5.3 and~5.5]{SH}. In this section the random data are
the supports, the signs and, in the odd case, the roots.

\begin{proposition}\label{prop:trace}
There are constants \(X_0=X_0(k)\ge4\) and \(M=M(k)\) such that
for \(m\ge n\), \(k\le\ell\le n/4\) and \(X=n/\ell\ge X_0\), setting
\begin{equation}\label{eq:t}
                   t=\floor{\ell\log(\e X)/16},
\end{equation}
we have
\[
               \Pr\!\left[\|H\|_{\op}>M\sqrt{\ell/d_0}\right]\le\e^{-t}.
\]
For odd \(k\) we additionally require \(t\mu\le d_0\).
\end{proposition}

We choose \(X_0\) large enough throughout that \(\ell\le t\le n\).
These inequalities follow from~\eqref{eq:t} since
\(\log(\e X)\to\infty\) and \(\log(\e X)/X\to0\).
A useful target is
\[
              \E\tr H^{2t}\ \le\ 2N(C_k\ell/d_0)^t .
\]
The factor \(N\) accounts for the starting row. The power \(t\)
comes from the number of repeated index uses forced by averaging the
signs. A direct count offers up to \(4t\) previously used indices per
step. To obtain \(\ell\) in the base of the power, we must control how
many of them can actually be used at the current row.

\subsection{Sign cancellation and active indices}

A step from row \(S\) specifies an index in the even case and an
unordered pair of distinct indices in the odd case. Write \(J_i\)
for this one- or two-element set at step \(i\). Given the starting row
and the step data, the next row is determined by toggling the residuals.
We distinguish different choices of \(J_i\) even for parallel edges.
For odd \(k\) we always write a pair as \((a,c)\) with \(a<c\).
This gives each undirected move from a specified row a unique ordering
of its indices.

\begin{lemma}\label{lem:traceidentity}
Condition on the supports and roots. With \(S_{i-1}\) denoting the
departure row of step \(i\),
\begin{equation}\label{eq:traceidentity}
 \E_b\tr H^{2t}
 =\sum_{\pi}\ \prod_{i=1}^{2t}(d_0+G_{S_{i-1}S_{i-1}})^{-1},
\end{equation}
where \(\pi\) ranges over closed walks of length \(2t\) in the graph
used for \(A\) in which every equation index occurs an even number of
times.
\end{lemma}
\begin{proof}
Expand the matrix products, then the signed sum in each adjacency
entry. A step \(S\to T\) has numerator \(\prod_{a\in J_i} b_a\)
and denominator \(\sqrt{\Gamma_{SS}\Gamma_{TT}}\).
Every arrival is paired with the following departure, cyclically,
giving the denominators in~\eqref{eq:traceidentity}.
Edge eligibility and all denominators are independent of the signs.
An index appearing an odd number of times gives mean zero. All other
sign products equal one.
\end{proof}

At a prefix of a walk let \(P\) be the set of indices used so far,
and let \(O\subseteq P\) consist of the \emph{active} indices,
those used an odd number of times. In a walk surviving the sign average
an index used \(2s\) times is active just before its second, fourth,
through \(2s\)-th uses. Consequently, if \(j_i\) is the number of
active indices in \(J_i\) just before step \(i\), then
\begin{equation}\label{eq:jtotal}
                 \sum_{i=1}^{2t}j_i
             =\begin{cases} t & k\ \text{even},\\ 2t & k\ \text{odd}.
               \end{cases}
\end{equation}
At odd arity it is the multiplicity of each individual index that matters.
For example the three pairs \(\{a,c\},\{c,f\},\{f,a\}\) have sign
product one even though no pair repeats.

Let \(S_0\) be the initial row and \(S\) the current row. Following
\cite[Section~5]{SH}, define the set of seen points and the excess by
\begin{equation}\label{eq:excess}
       W=S_0\cup\bigcup_{a\in P} C_a,\qquad
       \chi=\ell+r|P|-|W| .
\end{equation}
Only residuals enter this definition. The current row is contained in
\(W\). When a new index \(a\) first occurs, exactly \(r\) points of
\(C_a\) are outside \(S\). Put \(h(a)=|C_a\cap(W\setminus S)|\)
at that time. The index introduces \(r-h(a)\) new points and increases
\(\chi\) by \(h(a)\). For two new indices in one step the two residuals
are disjoint, so both counts use the same preceding \(W\) and add.
An old index adds no points. Thus \(\chi\) starts at zero, is
nondecreasing, and equals the sum of the \(h(a)\)'s so far.

\begin{lemma}[Active legal indices {\cite[Lemma~5.1]{SH}}]\label{lem:active}
At every prefix the number of active indices legal at the current row
is at most \((\ell+2\chi)/r\). It suffices that all steps have legal
residuals, disjoint within a pair.
\end{lemma}
\begin{proof}
Let \(U=(\bigcup_{a\in O} C_a)\setminus S_0\).
Each currently active \(a\) introduced \(r-h(a)\) points on its first
use. They lie in \(U\) and are distinct across these indices. Hence
\[
                 |U|\ge\sum_{a\in O}(r-h(a))\ge r|O|-\chi .
\]
Toggling a point twice restores its previous membership, whence
\[
             S\sd S_0=\mathop{\triangle}_{a\in O} C_a .
\]
Write \(b=|S\setminus S_0|=|S_0\setminus S|\).
Each point of \(S\setminus S_0\) occurs in an active residual, so
\(U\cap S=S\setminus S_0\). Every point in \(U\setminus S\)
has positive even multiplicity among active residuals, and each point
in \(S_0\setminus S\) has odd multiplicity. These disjoint sets outside
\(S\) account for at least \(2(|U|-b)+b\) incidences. Subtracting them
from all \(2r|O|\) incidences yields
\[
       \sum_{a\in O}|S\cap C_a|
              \le 2r|O|-2|U|+b\le 2\chi+\ell .
\]
A legal active index contributes \(r\) to the left side.
\end{proof}

This bound is useful even on a long walk. If every first use introduces
\(r\) new points, at most \(\ell/r\) active indices are available at
any step. A larger number requires first uses that revisit old points.
We next bound the probability cost of these revisits.

\subsection{Exposing only the indices already used}\label{sec:exposure}

Even the first edge of a walk in~\eqref{eq:traceidentity} can reveal
information about indices it does not use. Unused indices may increase
the diagonal at its departure row. At odd arity, knowing that the edge
was retained rules out any further legal index at its root at either
endpoint. We must remove both dependencies before exposing indices
in order of first use.

We bound the sum in~\eqref{eq:traceidentity} by a sum over sequences
that can be tested one step at a time. We first group the walks by the
information needed to bound the number of choices. Within each group we
relax the tests and enlarge the weights, following the fixed-sample
argument of~\cite[Section~5 and Proposition~9.3]{SH}.

\paragraph{Records.}
Fix a starting row \(S_0\). Classify an index by its status just before
the step. For a new index append the increment measured when its
residual is exposed. The possible entries are
\[
    \text{new with increment }h\in\{0,\ldots,r\},\qquad
    \text{old and inactive},\qquad \text{active}.
\]
For a pair, write the entries in increasing index order. The resulting
\emph{record} specifies neither index names nor rows. This is the
chronology count of~\cite[Lemma~5.2]{SH} specialized to our moves.
There are at most \((r+3)^{4t}\) records, since at most \(4t\) uses
are recorded. Every contributing walk has a unique record satisfying
\eqref{eq:jtotal}.

Fix any record \(\mathcal R\) with these totals, whether or not some
walk realizes it. It determines \(j_i\), the number of active entries
at step \(i\), and \(h_i\), the sum of the increments of the new entries
there. Define
\begin{equation}\label{eq:K}
    \chi_*=\sum_{i=1}^{2t}h_i,\qquad K=(\ell+2\chi_*)/r .
\end{equation}
A prefix matching the first \(i-1\) steps has
\(\chi=\sum_{s<i}h_s\le\chi_*\), so at most \(K\) active indices are
legal by Lemma~\ref{lem:active}. This bound holds even for a prefix
that cannot be completed to the record. It uses only nonnegativity
of the remaining prescribed increments. Also \(K\lesssim_k t\), since
\(\chi_*\le4rt\) and \(\ell\le t\).

\paragraph{Weights of index sequences.}
For this fixed \(\mathcal R\), let \(\pi=(J_1,\ldots,J_{i-1})\) be a
specified sequence of index sets, of size one or two as appropriate.
Let \(P=\bigcup_{s<i}J_s\) and let \(\mathcal F_\pi\) be the information
in the supports and roots of the indices in \(P\). In the even case
there are no roots. Put \(\omega_{\mathcal R}(\varnothing)=1\), and
write \(\omega=\omega_{\mathcal R}\) while the record is fixed.
A failed prefix and all its extensions have weight zero. For a prefix
of positive weight, the current row \(S\) and the sets \(O,W\) are
determined by \(\mathcal F_\pi\).

For a candidate next step \(J\), expose only the supports and roots
of \(J\setminus P\). Test the following conditions.
\begin{enumerate}
\item Every index is legal at \(S\) and its status and, if new, its
increment \(h(a)\) agree with the corresponding record entry. Compute
all increments from \(W,S\) as they stood before the step.
\item For odd \(k\) require a common root \(u\) and disjoint residuals.
If \(J\subseteq P\), require also
\(\pair_u^P(S)=\pair_u^P(T)=J\), where \(T\) is the arrival row.
If \(J\) contains a new index, omit this last test.
\end{enumerate}
For a passing step put
\begin{equation}\label{eq:prefixweight}
       \omega(\pi J)=\frac{\omega(\pi)}{d_0+g},
       \qquad g=G_{SS}(P).
\end{equation}
Otherwise put \(\omega(\pi J)=0\). In particular, \(g\) is computed
before exposing the new indices. At the next step the exposed set
is \(P\cup J\), and no earlier weight is recomputed.

\paragraph{Comparison with the trace.}
Every actual walk in~\eqref{eq:traceidentity} passes these tests for its
record. For two old indices this follows from Lemma~\ref{lem:monotone}
with \(P'=[m]\). For a pair with a new index we simply omitted
the retention test. Moreover
\(g\le G_{SS}\), so each factor in~\eqref{eq:prefixweight} is at least
the corresponding trace factor. Since all surviving terms are nonnegative,
we may sum over all index sequences passing the relaxed step tests for
their prescribed records. No additional terminal condition is needed. Thus
\begin{equation}\label{eq:dominate}
   \E_b\tr H^{2t}
      \le \sum_{S_0}\ \sum_{\mathcal R}
                  \ \sum_{|\pi|=2t}\omega_{\mathcal R}(\pi).
\end{equation}
Here the middle sum is over records satisfying~\eqref{eq:jtotal} and
the inner sum is over fixed sequences of index sets. The record
serves as a list of tests, with no conditioning on their future success.

\begin{lemma}[Iteration of conditional bounds]\label{lem:iterate}
Fix the record and starting row. Suppose deterministic bounds
\(B_i\ge0\) satisfy, for each \(1\le i\le2t\) and each fixed prefix
\(\pi\) of length \(i-1\),
\begin{equation}\label{eq:iteration}
  \E\!\left[\sum_J\omega(\pi J)\,\middle|\,\mathcal F_\pi\right]
          \le B_i\,\omega(\pi).
\end{equation}
Here \(J\) ranges over all possible next index sets. Then
\(\E\sum_{|\pi|=2t}\omega(\pi)\le\prod_{i=1}^{2t} B_i\).
\end{lemma}
\begin{proof}
The weight of a fixed prefix is \(\mathcal F_\pi\)-measurable, by
construction. Taking expectations in~\eqref{eq:iteration} separately
for each prefix and summing gives
\[
  \sum_{|\pi'|=i}\E\omega(\pi')
    =\sum_{|\pi|=i-1}\E\!\left[\E\!\left[
      \sum_J\omega(\pi J)\,\middle|\,\mathcal F_\pi\right]\right]
    \le B_i\sum_{|\pi|=i-1}\E\omega(\pi).
\]
Iterate from the empty prefix. The argument permits different prefixes
to use overlapping sets of indices.
\end{proof}

At a positive-weight prefix let \(A_i(\pi)\) count the choices of \(J\)
that pass the step tests. By~\eqref{eq:prefixweight}, the left side
of~\eqref{eq:iteration} is exactly
\[
          \omega(\pi)\,\frac{\E[A_i(\pi)\mid\mathcal F_\pi]}{d_0+g}.
\]
For a fixed sequence \(\pi\), the index set \(P\) is fixed before any
random data are drawn. Thus the data outside \(P\) remain independent
with their original laws given \(\mathcal F_\pi\). In particular the
fact that the prefix passes its tests imposes no condition on those data.
For example, a step that used two new indices did not test whether a
third, still unused index was legal at the same root.

\subsection{One-step estimates}

We work at a positive-weight prefix in~\eqref{eq:iteration}, since
a zero-weight prefix has only zero-weight extensions. The data
\(S,P,W,O,g\) are known given \(\mathcal F_\pi\). Each earlier step
uses at most two indices, so \(|P|\le2(i-1)\le4t\) and
\[
              |W\setminus S|=|W|-\ell=r|P|-\chi\le4rt .
\]

\begin{lemma}[First use]\label{lem:new}
There is a constant \(C_0=C_0(k)\) such that, with \(z=C_0t/n\),
the following estimates hold for an unused index \(a\), conditionally
on \(\mathcal F_\pi\). At even arity the probability that \(a\) is legal
with specified increment \(h\) is at most \((P_1/N)z^h\).
At odd arity the probability that \(a\) has a specified root \(u\), is
legal and has increment \(h\) is at most \(C_k(\mu/m)z^h\).
\end{lemma}
\begin{proof}
The legality probabilities, including the root requirement when present,
are \(P_1/N\) and at most \(C_k\mu/m\), respectively, by
Section~\ref{sec:matrices} and~\eqref{eq:legality}. Given legality and
the root in the odd case, the \(r\) exterior points of \(C_a\) form a
uniform sample outside \(S\), excluding the root if necessary. Indeed,
each possible exterior set has the same number of interior completions.
For \(h\ge1\), order the exterior points randomly and expose any \(h\)
specified positions first. Even if the root is outside \(S\), the
number of available points at each of these draws is at least
\[
       (n-\ell-1)-(h-1)\ge n-\ell-r\ge n/2 .
\]
At most \(4rt\) of them are in \(W\setminus S\).
Summing over the \(\binom rh\) choices of positions bounds the
conditional probability of increment \(h\) by
\[
          \binom rh\left(\frac{4rt}{n-\ell-r}\right)^h
                      \le (C_0 t/n)^h .
\]
For \(h=0\) the bound is one.
\end{proof}

For two new indices, compute both increments from the same preceding
\(W,S\). For a specified common root, the individual events in
Lemma~\ref{lem:new} are independent for distinct indices. Dropping
disjointness bounds their joint probability by the product of the
two estimates. We keep disjointness in the prefix tests, where it
ensures that the two increments add.

\begin{lemma}[Even arity]\label{lem:evenstep}
For \(k=2r\) one may take \(B_i=z^{h_i}(K/d_0)^{j_i}\)
in~\eqref{eq:iteration}.
\end{lemma}
\begin{proof}
For a new index the expected count is at most
\(m(P_1/N)z^{h_i}=d_0z^{h_i}\). Divide by \(d_0+g\).
For an old inactive index there are at most \(g\) legal choices,
so the normalized contribution is at most one. For an active index
there are at most \(K\) choices by Lemma~\ref{lem:active}, giving
at most \(K/d_0\). In both old cases \(h_i=0\).
\end{proof}

\begin{lemma}[Odd arity]\label{lem:oddstep}
For \(k=2r+1\), if \(t\mu\le d_0\), one may take
\[
                 B_i=C_k z^{h_i}(K/d_0)^{j_i/2}
\]
in~\eqref{eq:iteration}.
\end{lemma}
\begin{proof}
The denominator \(d_0+g\) is known at the prefix. We first bound the
conditional expected number of pairs passing the tests. Write \(j=j_i\)
and \(h=h_i\). For old pairs we count unordered edges once.
For a step involving a new index the record specifies the roles of
\(a,c\) in increasing order \(a<c\). In bounding the count we may drop
\(a<c\) while keeping the two roles and the requirement \(a\ne c\).
Every admissible step still appears in this larger count.

\paragraph{Two old indices.}
Here \(h=0\), and we test retention in the graph on \(P\).
There are at most \(g\) choices, one per counted root. This proves the
case \(j=0\). If \(j\ge1\), there are also at most \(K\) choices.
Indeed, each such pair contains a legal active index, and any one of
these indices has at most one partner by~\eqref{eq:retain}.
The normalized count is at most
\[
              \frac{\min(g,K)}{d_0+g}
                 \le\min(1,K/d_0)\le(K/d_0)^{j/2}
                    \qquad(j=1,2).
\]
The minimum matters when \(K>d_0\) and \(j=1\).

\paragraph{Two new indices.}
Now \(j=0\). Let the two specified increments be \(h',h''\).
For each of the \(n\) possible roots and at most \(m^2\) ordered
choices of distinct indices, use Lemma~\ref{lem:new} twice.
The cost before division is at most
\[
       nm^2(C_k\mu/m)^2 z^{h'+h''}
                       \lesssim_k n\mu^2 z^h
                       \lesssim_k d_0 z^h .
\]
Summing over the common root here accounts for the dependence
between the two moves.

\paragraph{One new index.}
The old index fixes the root. The conditional expected number of new
partners is at most \(m(C_k\mu/m)z^h\). We cannot use uniqueness of
the partner, since we omitted the retention test for this step.
If the old index is inactive, there are at most \(|P|\le4t\) choices for it,
giving a normalized contribution at most
\(4C_k(t\mu/d_0)z^h\le4C_kz^h\). This is the only use of the condition
\(t\mu\le d_0\).

If the old index is active, there are at most \(K\) choices. We need a
square root saving for this one active use. By~\eqref{eq:oddscale},
\[
     \frac{K\mu}{d_0}
       =\sqrt{\frac K{d_0}}\,\sqrt{\frac{K\mu^2}{d_0}}
       \lesssim_k\sqrt{\frac K{d_0}}\,\sqrt{\frac Kn}
       \lesssim_k\sqrt{\frac K{d_0}} ,
\]
where \(K\lesssim_k t\le n\) by~\eqref{eq:K}.
Multiplying by \(C_k z^h\) gives the required estimate.
\end{proof}

\subsection{From the records to the spectral norm}

\begin{lemma}\label{lem:momenttrace}
Under the assumptions of Proposition~\ref{prop:trace},
\begin{equation}\label{eq:recordsum}
   \E\tr H^{2t}\le
      N\left(\frac{C_k\ell}{d_0}\right)^t
          \sum_{\chi_*\ge0} z^{\chi_*}(1+2\chi_*/\ell)^t .
\end{equation}
\end{lemma}
\begin{proof}
Take expectations over the supports and roots in~\eqref{eq:dominate}.
For each fixed initial row and record, apply Lemma~\ref{lem:iterate}
with the bounds of Lemmas~\ref{lem:evenstep} and~\ref{lem:oddstep}.
The powers of \(z\) multiply to \(z^{\chi_*}\).
By~\eqref{eq:jtotal}, the exponent of \(K/d_0\) is
\(\sum_i j_i=t\) at even arity and \(\frac12\sum_i j_i=t\) at odd arity.
In either case the expected weight summed over sequences for this
record is at most
\[
    C_k^{2t}z^{\chi_*}(K/d_0)^t
       = C_k^{2t}z^{\chi_*}\left(\frac{\ell+2\chi_*}{r d_0}\right)^t .
\]
There are at most \((r+3)^{4t}\) records of each total excess.
Absorb this factor into the constant in the base and sum over all
total excesses and \(N\) initial rows.
\end{proof}

\begin{proof}[Proof of Proposition~\ref{prop:trace}]
The factor \((1+2\chi_*/\ell)^t\) in~\eqref{eq:recordsum} is at most
\(\exp(2t\chi_*/\ell)\). Thus the series is bounded by a geometric
series with ratio
\[
        z\e^{2t/\ell}
           \le \frac{C_0\log(\e X)}{16X}(\e X)^{1/8}\le\tfrac12
\]
for all \(X\ge X_0(k)\) after enlarging \(X_0\), by~\eqref{eq:t}.
The sum is therefore at most two.

It remains to check that the trace is long enough. The binomial estimate
from Section~\ref{sec:count} gives \(\log N\le\ell\log(\e X)\le32t\),
since \(\floor{x}\ge x/2\) for \(x=\ell\log(\e X)/16\ge1\).
Since \(H\) is real
symmetric, the trace of \(H^{2t}\) is the sum of the \(2t\)-th powers
of its eigenvalues and dominates \(\|H\|_{\op}^{2t}\). Bounding the
expectation from below on the event in question gives
\[
    \Pr[\|H\|_{\op}> M\sqrt{\ell/d_0}]
             \le 2N(C_k/M^2)^t\le\e^{-t}
\]
on taking \(M^2\ge C_k\e^{34}\).
\end{proof}

The two constraints on \(t\) can now be read separately. The row count
requires \(t\) at least a constant times \(\log N\). In fact
\(\binom n\ell=\prod_{i=0}^{\ell-1}(n-i)/(\ell-i)\ge X^\ell\), so
\(t\asymp\log N\). The cost of revisits requires
\((t/n)\exp(2t/\ell)\) small. If \(t=c\ell\log n\), the latter
expression is \(c(\log n)n^{2c}/X\), which diverges for \(X=n^{o(1)}\).
With~\eqref{eq:t} the bound depends only on \(X\), and tends to zero
however slowly \(X\) tends to infinity.

\section{From the spectral bound to SoS certificates}\label{sec:certificates}

The trace argument is probabilistic. The inequalities converting a
matrix bound to a certificate hold on every instance and, at odd arity,
for every choice of roots. We derive the certificates of
Schmidhuber and Hastings~\cite[Sections~9 and~10.2]{SH} in terms of
degree-\(2\ell\) pseudoexpectations. This form will let us average
over subsets of equations without choosing a common rooting.

\subsection{Identities on a fixed instance}

Recall \(v_S=x^S\) for \(|S|=\ell\) and \(\Gamma=G+d_0I_N\).
For any degree-\(2\ell\) pseudoexpectation \(L\), factoring
\(\|H\|_{\op}\Gamma\pm A\) as sums of rank-one positive semidefinite
matrices and using \(v_S^2=1\) gives
\begin{equation}\label{eq:ray}
                |L(v^\top A v)|\le\|H\|_{\op}(\tr G+Nd_0).
\end{equation}
Each square obtained by this factorization is the square of a linear
combination of the \(x^S\)'s. For even \(k\), dividing by \(mP_1\)
and applying~\eqref{eq:evenrep} gives
\begin{equation}\label{eq:evencert}
                       |L(V)|\le2\|H\|_{\op}.
\end{equation}

For odd \(k\), recall \(Y_u\) from~\eqref{eq:group}. Two errors arise
in replacing the cross terms of \(\sum_u Y_u^2\) by the retained matrix.
Let \(N_{\rm int}\) count \emph{ordered} pairs of distinct indices
with a common root and intersecting residuals. Let \(D_{\rm miss}\)
count deleted \emph{undirected} edges of the full graph, with multiplicity.

\begin{lemma}[Odd certificate {\cite[Lemma~9.2]{SH}}]\label{lem:oddcert}
For any rooting and any degree-\(2\ell\) pseudoexpectation \(L\),
\begin{equation}\label{eq:oddvalue}
 (L(V))^2\le\frac{n}{m^2}
 \left[m+N_{\rm int}+\frac{2\|H\|_{\op}}{P_2}(\tr G+Nd_0)
                  +\frac{4D_{\rm miss}}{P_2}\right].
\end{equation}
\end{lemma}
\begin{proof}
Positivity of \(L((V-L(V))^2)\) gives \(L(V)^2\le L(V^2)\).
Expanding the squares in the identity
\[
        n\sum_u Y_u^2-(mV)^2
              =\sum_{u<v}(x_uY_u-x_vY_v)^2
\]
verifies it using \(x_u^2=1\). Since \(k\le\ell\), both applications
of positivity are within degree \(2\ell\). Thus
\begin{equation}\label{eq:sq}
              m^2 L(V)^2\le n L\left(\sum_u Y_u^2\right).
\end{equation}

In \(\sum_u Y_u^2\) the diagonal terms sum to \(m\).
Each ordered intersecting pair contributes a signed character and
has moment at most one in absolute value by~\eqref{eq:momentbound}.
For a disjoint unordered pair \(\{a,c\}\) with a common root, put
\(p_{ac}=b_ab_c x^{C_a\sd C_c}\).
The two orders contribute \(2p_{ac}\) to the sum. On the matrix side
each retained undirected edge for this pair contributes \(2p_{ac}\)
to \(v^\top A v\). If \(W_{ac}\) of its \(P_2/2\) edges are retained,
the precise identity for this pair is
\[
    2p_{ac}=\frac{2}{P_2}\big(2W_{ac}p_{ac}\big)
                +\frac4{P_2}\left(\frac{P_2}2-W_{ac}\right)p_{ac}.
\]
The first terms sum to \(2v^\top A v/P_2\).
The missing edge counts in parentheses sum to \(D_{\rm miss}\).
Since \(\deg p_{ac}=4r\le2\ell\), its moment has modulus at most
one. Substitution in~\eqref{eq:sq} and use of~\eqref{eq:ray}
prove~\eqref{eq:oddvalue}.
\end{proof}

\subsection{What the edge selection discards}

The choice of exactly two legal indices per root gives uniqueness in
the walk count. Its cost in the certificate is controlled by the
frequency of \emph{three} legal indices at the same row and root.
We give the first moment argument from the proof of
\cite[Lemma~9.4]{SH}. We will need only constant success probability
at this stage, so we can allow \(\mu\) to be a small constant.

\begin{lemma}\label{lem:errors}
In the odd model of Section~\ref{sec:odd},
\[
 \E\tr G\le Nd_0,\qquad
 \E N_{\rm int}\lesssim_k m^2/n^2,\qquad
 \E D_{\rm miss}\lesssim_k\mu N d_0 .
\]
\end{lemma}
\begin{proof}
Each root counted in \(G_{SS}\) provides a legal disjoint pair at \(S\).
Each pair counted by \(Q\) has \(P_2\) legal starting rows.
Thus \(\tr G\le P_2 Q\), whose expectation is \(Nd_0\).

For the second estimate, the two roots agree with probability \(1/n\).
Given agreement and the first residual, each of its \(2r\) points
belongs to the second residual with probability \(2r/(n-1)\).
Summing over the \(m(m-1)\) ordered choices gives
\(\E N_{\rm int}\le m(m-1)(2r)^2/[n(n-1)]\lesssim_k m^2/n^2\),
since \(n\ge4k\).

By~\eqref{eq:retain}, each deleted edge at root \(u\) has an endpoint
\(S\) with at least three legal indices at \(u\). Assign the edge to
one such endpoint, breaking ties arbitrarily.

Fix \(u,S\) and let \(\nu=|\pair_u(S)|\). If \(\nu<3\) no edges
are assigned there. Otherwise each pair of indices determines at most
one incident edge, so the number assigned is at most
\(\binom{\nu}{2}\le3\binom{\nu}{3}\). Hence
\[
                D_{\rm miss}\le3\sum_{u,S}\binom{|\pair_u(S)|}{3}.
\]
Put \(p=\Pr[a\in\pair_u(S)]\) for a fixed \(u,S\). Expanding the binomial
coefficient as a sum over triples of distinct indices and using their
independence gives mean \(\binom m3p^3\le(mp)^3/6\lesssim_k\mu^3\)
by~\eqref{eq:legality}. Summation yields
\(\E D_{\rm miss}\lesssim_k nN\mu^3\lesssim_k\mu Nd_0\)
by~\eqref{eq:oddscale}. No independence across rows is needed.
\end{proof}

\begin{proposition}\label{prop:certificate}
Under the assumptions of Proposition~\ref{prop:trace}, for all sufficiently
large \(n\) depending only on \(k\), with probability at least \(3/4\)
over \(I\), every degree-\(2\ell\) pseudoexpectation \(L\) satisfies
\begin{align}
   |L(V)| &\lesssim_k \sqrt{\ell/d_0}
                                      &&\text{if \(k\) is even},\label{eq:evenc}\\
   (L(V))^2 &\lesssim_k n/m+1/n+\sqrt{\ell/d_0}+\mu
                                      &&\text{if \(k\) is odd}.\label{eq:oddc}
\end{align}
\end{proposition}
\begin{proof}
The spectral estimate fails with probability at most \(\e^{-t}\le1/10\)
for large enough \(n\), uniformly in \(\ell\). Indeed,
\(\ell\log(\e n/\ell)\) is increasing on \([k,n]\), so even its
minimum tends to infinity. At even arity~\eqref{eq:evencert} thus
gives~\eqref{eq:evenc} with probability at least \(9/10\).

For odd \(k\), each quantity in Lemma~\ref{lem:errors} exceeds twenty
times its stated mean bound with probability at most \(1/20\), by
nonnegativity. Let \(E\) be the event that these three bounds and
the norm bound all hold. For the random instance \(I\) and the auxiliary
rooting \(\mathbf u\),
\[
               \Pr_{I,\mathbf u}(E)\ge 1-3/20-1/10=3/4.
\]
In~\eqref{eq:oddvalue} the first two contributions after scaling are
\(n/m\) and \(O_k(1/n)\). For the last two use
\[
            \frac{nNd_0}{m^2P_2}=\frac{n\E Q}{m^2}\le\frac12 .
\]
They contribute \(O_k(\sqrt{\ell/d_0})\) and \(O_k(\mu)\), respectively.
This proves~\eqref{eq:oddc} simultaneously for all \(L\) on \(E\).

To remove the auxiliary randomness, let
\(p(I)=\Pr_{\mathbf u}[E\mid I]\). All rootings have positive probability
given \(I\), so \(p(I)>0\) precisely when a successful rooting exists.
Since the conclusion of~\eqref{eq:oddc} is independent of the rooting,
\[
 \Pr_I[\text{\eqref{eq:oddc} holds for all }L]
   \ \ge\ \Pr_I[p(I)>0]\ \ge\ \E_I p(I)
   \ =\ \Pr_{I,\mathbf u}(E)\ \ge\ 3/4 .
\]
This average bound gives no uniform lower bound on \(p(I)\) for an
individual instance.
\end{proof}

\section{The degree at fixed accuracy}\label{sec:degree}

There are two reasons to work with the optimum \(Z_D\) from~\eqref{eq:Z}.
First, adding equations at odd arity increases \(\mu\) and can make the
last error in~\eqref{eq:oddc} large. Instead we analyze one sample size
and compare expected optima. Second, a constant probability of exact
satisfaction at low degree suffices for an exponentially reliable lower
bound at fixed accuracy. Both steps use the fact that the feasible set
of pseudoexpectations is fixed before sampling.

\subsection{A common concentration estimate}

We give the elementary bounded differences argument
of McDiarmid~\cite{McD}, including the exponential moment estimate
of Hoeffding~\cite{Hoeffding}. All random variables used here have
finite support.

\begin{lemma}\label{lem:concentration}
Let \(Y_1,\ldots,Y_s\) be independent. If changing coordinate \(i\)
can change \(f(Y_1,\ldots,Y_s)\) by at most \(c_i\), then for either
choice of sign and \(u>0\),
\[
   \Pr[\pm(f-\E f)\ge u]\le
            \exp\!\left(-\frac{2u^2}{\sum_{i=1}^s c_i^2}\right)
\]
when \(\sum_i c_i^2>0\).
\end{lemma}
\begin{proof}
First let \(Y\) have mean zero in an interval of length \(c\).
For \(\phi(\lambda)=\log\E\exp(\lambda Y)\), differentiating the
finite sum gives
\[
   \phi''(\lambda)
   =\frac{\E[Y^2\e^{\lambda Y}]}{\E\e^{\lambda Y}}
         -\left(\frac{\E[Y\e^{\lambda Y}]}{\E\e^{\lambda Y}}\right)^2 .
\]
This is a variance under the probabilities proportional to
\(\Pr[Y=y]\e^{\lambda y}\). Under any probabilities on the interval,
variance is at most the mean squared distance from the midpoint, hence
at most \(c^2/4\). Since \(\phi(0)=\phi'(0)=0\), integrating twice gives
\(\E\e^{\lambda Y}\le\e^{\lambda^2c^2/8}\) for \(\lambda\ge0\).

Let \(M_i=\E[f\mid Y_1,\ldots,Y_i]\) and \(M_0=\E f\). Given the
first \(i-1\) coordinates, \(M_i\) is a function of \(Y_i\) obtained
by averaging over the same future coordinates for every possible value
of \(Y_i\). Its range has length at most \(c_i\).
The difference \(M_i-M_{i-1}\) has conditional mean zero, so the preceding
estimate applies conditionally. Using it first for \(i=s\), then for
\(i=s-1\) and so on, gives
\[
     \E\e^{\lambda(f-\E f)}
          \le\exp\!\left(\lambda^2\sum_i c_i^2/8\right).
\]
On the upper tail the integrand is at least \(\e^{\lambda u}\).
Taking \(\lambda=4u/\sum_i c_i^2\) proves the upper bound. Apply the
same proof to \(-f\) for the lower tail.
\end{proof}

Write \(I_s\) for an instance consisting of \(s\) independent equations
on the same \(n\) variables.
For a fixed assignment \(x\), the signed monomials in \(V_{I_s}(x)\)
are independent with mean zero and values in \(\{-1,1\}\).
Lemma~\ref{lem:concentration} with all \(c_i=2/s\) gives
\begin{equation}\label{eq:truth}
             \Pr[V_{I_s}(x)>2\eps]\le\e^{-2s\eps^2}.
\end{equation}
For any \(L\), replacing one equation changes \(L(V_{I_s})\) by
at most \(2/s\) by~\eqref{eq:momentbound}. Maximizing over the same
set of \(L\)'s preserves this bound in both directions. Thus for
every fixed even \(D\ge k\),
\begin{equation}\label{eq:concentration}
     \Pr[\pm(Z_D(I_s)-\E Z_D(I_s))\ge u]\le\e^{-su^2/2}.
\end{equation}

\begin{lemma}[Increasing the sample size]\label{lem:sample}
For fixed \(n,D\) and \(1\le s\le m\),
\(\E Z_D(I_m)\le\E Z_D(I_s)\).
\end{lemma}
\begin{proof}
Given \(I_m\), choose \(J\) uniformly from the \(s\)-subsets of the
index set. Each equation is included with probability \(s/m\).
For the subinstance \(I_J\) this gives \(\E_J V_{I_J}=V_{I_m}\)
as a polynomial identity. Therefore
\[
 Z_D(I_m)=\max_L \E_J L(V_{I_J})
            \le\E_J\max_L L(V_{I_J})=\E_J Z_D(I_J).
\]
Unconditionally the \(s\) selected equations have the independent law
of \(I_s\). Taking expectations proves the claim.
\end{proof}

Here we average over all subsets before taking a bound on the full
objective. For comparison, the odd-arity extension to larger samples
in~\cite[Lemma~9.6]{SH} combines certificates from disjoint blocks.

\subsection{The sample size needed at a given level}

\begin{proposition}\label{prop:level}
There exist \(A_0\ge1\), \(X_1\ge4\) and \(n_1\) depending only on
\(k,\eps\) such that for \(n\ge n_1\), \(k\le\ell\le n/X_1\) and
\[
                m\ge m_0=\ceil{A_0 n^{k/2}/\ell^\alpha},
\]
we have
\(\Pr[D_\eps(I_m)>2\ell]\le\e^{-m\eps^2/8}\).
\end{proposition}
\begin{proof}
Put \(X=n/\ell\). Since \(A_0 n X^\alpha\ge n\), rounding gives
\(n\le A_0 n X^\alpha\le m_0\le2 A_0 n X^\alpha\).
First use exactly \(m_0\) equations. In the even case \(\alpha=r-1\) and
\[
             d_0\asymp_k m_0 X^{-r}\asymp_k A_0\ell .
\]
For odd \(k\) we have \(\alpha=r-1/2\), so
\[
    \mu\asymp_k A_0 X^{-1/2},\qquad
    d_0\asymp_k n\mu^2\asymp_k A_0^2\ell,\qquad
    \frac{t\mu}{d_0}\lesssim_k
                      \frac{\log(\e X)}{A_0\sqrt X}.
\]
The last quantity is at most one for \(X\) sufficiently large.
When \(X\ge X_0(k)\) and the trace hypotheses hold,
Proposition~\ref{prop:certificate} bounds all degree-\(2\ell\) pseudoexpectations
simultaneously. With probability at least \(3/4\) we have
\begin{align*}
      |L(V)|&\lesssim_k A_0^{-1/2} && (k\text{ even}),\\
      L(V)^2&\lesssim_k
       \frac1{A_0 X^\alpha}+\frac1n+\frac1{A_0}
                 +\frac{A_0}{\sqrt X} && (k\text{ odd}).
\end{align*}
Choose the constants in the following order, accounting for the
implicit factors depending on \(k\). First take \(A_0\) large enough
to make the even bound at most \(\eps\) and the two terms of the odd
bound involving \(1/A_0\) together at most \(\eps^2/3\). With \(A_0\)
fixed, choose \(X_1\ge X_0(k)\) so that \(t\mu\le d_0\) and the term
involving \(A_0/\sqrt X\) contributes at most \(\eps^2/3\) whenever
\(X\ge X_1\). Finally take \(n_1\) large enough for
Proposition~\ref{prop:certificate}, for the \(1/n\) term to contribute
at most \(\eps^2/3\), and for \(\e^{-n_1\eps^2/8}<3/4\).

With \(D=2\ell\) this gives \(\Pr[Z_D(I_{m_0})\le\eps]\ge3/4\).
If the mean exceeded \(3\eps/2\), this would be a lower deviation
of at least \(\eps/2\), of probability at most
\(\e^{-m_0\eps^2/8}<3/4\) by~\eqref{eq:concentration} and \(m_0\ge n_1\).
By Lemma~\ref{lem:sample}, \(\E Z_D(I_m)\le3\eps/2\) for every
\(m\ge m_0\). Apply the upper tail in~\eqref{eq:concentration} at
\(\eps/2\) and use~\eqref{eq:dual}.
\end{proof}

\subsection{Matching the two degree bounds}

\begin{proof}[Proof of Theorem~\ref{thm:main}]
First consider \(n\ge n_0\), where \(n_0\ge n_1\) will depend only
on \(k,\eps\). Choose \(B\ge k\) with \(B^\alpha\ge2A_0\), and set
\(\ell=\ceil{B R_+}\). Since \(B R_+\le\ell\le(B+1)R_+\)
and \(m=n^{k/2}/R^\alpha\),
\[
 \frac{A_0n^{k/2}}{\ell^\alpha}
        \le \frac{A_0}{B^\alpha}m\le m/2,\qquad
 \frac n\ell\ge\frac{\min\{n,\Delta^{1/\alpha}\}}{B+1}.
\]
Thus \(m_0\le\ceil{m/2}\le m\). Taking both \(n_0\) and
\(C^{1/\alpha}\) at least \((B+1)X_1\) ensures \(k\le\ell\le n/X_1\)
whenever \(m\ge Cn\). Proposition~\ref{prop:level} gives
\(D_\eps(I_m)\le 2(B+1)R_+\) except with probability \(\e^{-m\eps^2/8}\).

\newpage
For the lower bound put \(w=\floor{\eta_kR}\) as in
Proposition~\ref{prop:width}. If \(w<2k\), then \(R_+\) is bounded
in terms of \(k\) and the convention \(D_\eps\ge k\) suffices.
Otherwise \(\eta_k R\ge2k\) and \(\eta_k<1\), so \(R_+=R\) and
\(D=2\floor{w/2}\ge\eta_k R-2\ge\eta_k R_+/2\). By Proposition~\ref{prop:width} and Lemma~\ref{lem:lift},
with probability at least \(3/4\) there exists a degree-\(D\)
pseudoexpectation satisfying all equations. Hence
\(\Pr[Z_D(I_m)=1]\ge3/4\) by~\eqref{eq:momentbound}.
Take \(u=(1-2\eps)/2>0\). If \(\E Z_D(I_m)<1-u\), the probability
of reaching one is at most \(\e^{-mu^2/2}<3/4\) for large enough
\(n_0\). Thus \(\E Z_D(I_m)\ge1-u=2\eps+u\).
Using the other tail of~\eqref{eq:concentration} gives
\[
        \Pr[D_\eps(I_m)\le D]
           =\Pr[Z_D(I_m)\le2\eps]\le\e^{-m(1-2\eps)^2/8}.
\]
The two failure probabilities sum to at most
\(2\e^{-\gamma m}\le\e^{-\gamma m/2}\) for sufficiently large \(C\),
where \(\gamma=\min\{\eps^2,(1-2\eps)^2\}/8\).

For \(k\le n<n_0\), apply~\eqref{eq:truth} to all \(2^n\) assignments.
When \(C\ge(\log2)/\eps^2\) the failure probability is at most
\(2^n\e^{-2m\eps^2}\le\e^{-m\eps^2}\).
On the complementary event write \(\one_y(x)=2^{-n}\prod_i(1+x_i y_i)\).
Exactly one of these indicators is one at any given \(x\), and
\[
      2\eps-V_I(x)=\sum_{y\in\{-1,1\}^n}
             \left(\sqrt{2\eps-V_I(y)}\,\one_y(x)\right)^2 .
\]
This proves \(k\le D_\eps(I)\le2n\). Since \(1\le R_+\le n<n_0\),
the constants can be chosen uniformly over this range as well.
Taking \(C\) larger and \(c\) smaller to meet the bounds in both
ranges proves the theorem.
\end{proof}

\section{Open Problems}

How does the degree depend on \(\eps\) when \(\eps\to0\)?
For instance, suppose \(R\to\infty\) and \(\eps^2\Delta\to\infty\).
The sample scale \(m\asymp_k\eps^{-2}n^{k/2}/\ell^\alpha\) discussed
in~\cite[Remark~11.13 and Section~14]{SH} suggests the degree
\(R\eps^{-4/(k-2)}\). Is this the correct order throughout this regime?
Theorem~\ref{thm:exact} gives only \(\Omega_k(R)\), and the choice of
\(X_1\) in Proposition~\ref{prop:level} depends on the accuracy.

\paragraph{Use of AI tools.}
The authors initiated and guided this line of research,
which grew out of earlier investigations into Boolean
cardinality constraints and the approximation limits of
probabilistic circuits. OpenAI's GPT was used
in developing the mathematical arguments, drafting the
manuscript, and refining its exposition and language
through successive revisions. The authors directed these
revisions, including the expansion of condensed proofs,
and personally checked the correspondence between the
formalized Lean statements and the mathematical claims
in the paper. The authors take full responsibility for
the work.

\section*{Formal Verification}
\phantomsection
\addcontentsline{toc}{section}{Formal Verification}
Using Lean 4 and Mathlib, we formalized both main theorems
and all intermediate results in the forms used in their proofs.
We also checked that the formal statements match the
intended mathematical claims.

\clearpage
\phantomsection

\end{document}